\documentclass[%
 reprint,
superscriptaddress,
 amsmath,amssymb,
 aps,
 prx
]{revtex4-2}

\usepackage[T1]{fontenc}
\usepackage{graphicx}% Include figure files
\usepackage{dcolumn}% Align table columns on decimal point
\usepackage{bm}% bold math
\usepackage[dvipsnames]{xcolor}
\definecolor{linkcolor}{rgb}{0,0,0.6}
\usepackage[colorlinks=true, linkcolor=blue, urlcolor=black, citecolor=red]{hyperref}
\usepackage{physics}
\usepackage{float}
\usepackage{amsmath}
\usepackage{enumitem}

\usepackage[normalem]{ulem}

\begin{document}

\title{Curvature-induced Casimir effect in analogue vacua}

\author{Loïc Malgrey}
\affiliation{%
CNRS, ENS de Lyon, LPENSL, UMR5672, 69342 Lyon cedex 07, France
}%
\author{Baptiste Bermond}
\affiliation{%
Laboratoire Kastler Brossel, Coll\`ege de France, CNRS,
ENS-Universit\'e PSL, Sorbonne Universit\'e, 11 Place Marcelin Berthelot,
75005 Paris, France
}%
\author{Andrei A. Fedorenko}
\affiliation{%
CNRS, ENS de Lyon, LPENSL, UMR5672, 69342 Lyon cedex 07, France
}%

\author{Jean-Marie Stéphan}
\affiliation{%
CNRS, ENS de Lyon, LPENSL, UMR5672, 69342 Lyon cedex 07, France
}%

\author{David Carpentier}
\affiliation{%
CNRS, ENS de Lyon, LPENSL, UMR5672, 69342 Lyon cedex 07, France
}%

\date{\today}

\begin{abstract}
How does the curvature of spacetime modify the Casimir effect? 
Quantum field theory predicts that 
curvature of spacetime changes the nature of the vacuum confined between boundaries, but this prediction 
cannot be tested in the gravitational vacuum. Analogue vacua, the ground states of gapless quantum matter
whose excitations propagate in an emergent spacetime, offer a way around this obstacle. Here we show that
in one spatial dimension, a position-dependent velocity of the excitations adds a curvature contribution
to the Casimir energy. 
This contribution originates from the trace anomaly of the quantum field theory and depends only on its central charge and the velocity profile. 
It competes with the flat-spacetime Casimir contribution and can reverse the sign of the corresponding Casimir force. 
This sign is controlled solely by the spatial frequency of the modulation, with no change to the boundaries or to the medium. 
We compare this prediction with exact solutions of minimal lattice models, which provide controlled, ultraviolet regularized realizations of an analogue vacuum. 
The models we consider are free fermions with modulated hopping and the interacting, nonintegrable 
$J_1-J_2$ spin chain. We consider the Casimir energy contributions on rings, open chains and quasi-one-dimensional geometries. 
In all cases, curved-spacetime field theory predicts the finite-size correction to the ground-state energy accurately, even for chains of a few tens of sites. Our results identify the finite-size energy of inhomogeneous quantum simulators as a direct probe of vacuum energy in curved spacetime.
\end{abstract}

\maketitle

\section{Introduction and main results}

\subsection{Introduction}

In quantum physics, the vacuum is not empty: it acquires a physical nature,
which can be described either in terms of virtual particles or as the
fluctuations of a quantum field. Two of the most striking manifestations of
this quantum nature arise when the vacuum is confined by boundaries, or when
it is placed in a curved spacetime. In this article we discuss a new property
of the vacuum when both effects are combined. 
We argue that this property is shared by any analogue vacuum whose excitations 
propagate in an emergent curved spacetime, and we establish it quantitatively on minimal lattice models.

In 1948, Hendrik B.~G.~Casimir showed that two neutral conducting plates
placed in vacuum attract each other~\cite{Casimir1948}. Nearly fifty years
later, this prediction was confirmed with torsion-pendulum and atomic-force
measurements~\cite{Lamoreaux1997,Mohideen1998}, followed by measurements of
increasing precision and in various
geometries~\cite{Bressi2002,Decca2007,Klimchitskaya2009}. 
The Casimir force manifests the modification of electromagnetic vacuum fluctuations induced by the conducting plates.
While the force identified by Hendrik B.~G.~Casimir between parallel plates is attractive,  its sign and magnitude depend on the boundary conditions imposed on the electromagnetic field~\cite{asorey2013attractive}, and on the material properties of the
interacting bodies and of the medium between them~\cite{Woods2016,Munday2009}.
Beyond probing the structure of the quantum vacuum, this tunability has
practical consequences for micro- and nanoelectromechanical systems~\cite{Chan2001,Spreng2024}.

The nature of a quantum vacuum is also affected by the curvature of spacetime in which it is embedded. 
In 1975, Hawking showed that vacuum fluctuations are modified in
the vicinity of a black-hole event horizon, leading to the emission of
thermal radiation~\cite{Hawking1975}. Shortly after, Christensen and Fulling
established that the Hawking effect can be traced back to the trace anomaly of
quantum field theory in curved spacetime~\cite{Christensen1977}. This anomaly
redistributes the vacuum energy density, and therefore modifies the total
vacuum energy. 
Given that the Casimir effect is an effective probe of the quantum nature of spacetime, 
it is natural to ask whether, and how, a Casimir effect
persists in a curved spacetime. 
This question was raised by DeWitt in
1975~\cite{DeWitt1975}:  the Casimir effect does persist, and in $1+1$ dimensions it
originates from the same trace anomaly responsible for the Hawking
effect~\cite{Dowker1976,Setare2001}. The Casimir effect has since been studied
in a variety of backgrounds, including weak gravitational
fields~\cite{Sorge2005,Fulling2007}, expanding
universes~\cite{Brevik2000,BezerradeMello2017}, de~Sitter
spacetime~\cite{Saharian2011}, and black-hole
geometries~\cite{Bezerra2017,Muniz2018,Sorge2019,Wilson2020}. All of these
situations, however, are beyond the reach of experimental measurements. 
Indeed, testing how Casimir energy couples to the
Earth's gravitational field remains an ongoing experimental
challenge~\cite{Calloni2002,Avino2020}. Moreover, whether spacetime curvature
can \emph{qualitatively} alter the Casimir effect, for instance by reversing
the sign of the Casimir force, has remained largely unexplored.

Today, the Casimir effect is not only understood as a property of the electromagnetic vacuum but also 
of analogue vacua.  
It arises as a consequence
of three essential ingredients~\cite{Kardar1999}: (i) the existence of
massless quantum or critical fluctuations of an underlying field, such as the
electromagnetic field in vacuum or the order parameter at a critical point;
(ii) boundary conditions that modify the spectrum of these fluctuations; and
(iii) the absence of any characteristic large length scale other than the system
size. In this broader sense, Casimir forces have been measured far from the
electromagnetic vacuum, most notably as critical Casimir forces in
superfluid helium films~\cite{Garcia1999,Ganshin2006} and in binary liquid
mixtures~\cite{Fukuto2005,Hertlein2008,Maciolek2018}, where the role of the
vacuum is played by the critical medium. 
More generally,
the ground state of any gapless quantum system whose low-energy excitations
are described by a relativistic field theory constitutes an \emph{analogue
vacuum}, with the velocity of these excitations playing the role of the speed
of light. Such emergent relativistic descriptions are diverse: phonons in
superfluids and Bose--Einstein condensates, Bogoliubov excitations of fluids
of light~\cite{Carusotto2013}, quasiparticles in
graphene~\cite{Novoselov2005} and Weyl semimetals~\cite{Wan2011}, and the
low-energy modes of gapless one-dimensional systems, described by
Luttinger-liquid theory~\cite{Haldane_1981}.
For $1+1$ dimensional quantum systems described by a Luttinger liquid theory, 
the Casimir energy of the low-energy
field theory emerges as the finite-size $1/L$ correction of the ground state energy. 
It is set by the central charge and the velocity of the low-energy excitations~\cite{Blote1986,Affleck1986}. Casimir forces mediated
by the phonon vacuum of superfluids have been predicted~\cite{Roberts2005,%
Recati2005,Schecter2014,Marino2017,Fujii2022}, and a phonon Casimir pressure
was recently reported in solid helium~\cite{Todoshchenko2024}; the Casimir
energy of lattice fermions has likewise been studied in
detail~\cite{Ishikawa2020,Mandlecha2022,Mula2021}.

The same emergence of relativistic excitations underlies the program of
analogue gravity, initiated by Unruh~\cite{Unruh1981}, in which the
low-energy excitations of a medium propagate in an effective curved
spacetime~\cite{Barcelo2011,Barcelo2026}. This program has led to the
observation of the analogue Hawking
effect~\cite{Weinfurtner2011,Steinhauer2016,MunozdeNova2019} and to quantum
field simulators of expanding and curved spacetimes~\cite{Eckel2018,%
Viermann2022,Sparn2024}. 
The simplest way to create a curvature in an analogue spacetime is
to make the velocity of the excitations position-dependent. This
only requires a slow spatial variation of the parameters of the medium. This
is realized, for instance, by the density profile of one-dimensional
quasicondensates~\cite{Tajik2023}, by tailored flows in polariton
fluids~\cite{Falque2025} and superfluid helium~\cite{Svancara2024}, by
spatially varying impedances in superconducting
circuits~\cite{Wilson2011,Lahteenmaki2013}, and by position-dependent
couplings in lattice systems, including superconducting-qubit
chains~\cite{Shi2023}, photonic lattices~\cite{Wang2020NSR}, programmable
quantum processors~\cite{Rhyno2026} and proposed cold-atom
implementations~\cite{Boada2011,RodriguezLaguna2017Unruh}.
On the theory side, such inhomogeneous critical
systems are described by conformal field theories in curved
backgrounds~\cite{Dubail2017a,Dubail2017b,RodriguezLaguna2017Rainbow,Moosavi2024},
and include the rainbow chain~\cite{Ramirez2014,Ramirez2015} and the
sine-square deformation~\cite{Hikihara2011,Katsura2012,Okunishi2016}.

These two lines of research, analogue Casimir effect and analogue curved
spacetimes, have so far remained largely separate. On the
one hand, the Casimir energy of inhomogeneous fermionic chains with open
boundaries was shown to be governed, for weak deformations, by an effective
``optical'' length of the chain, without any curvature
contribution~\cite{Mula2021}. On the other hand, in the continuum, the exact
operator mapping of an inhomogeneous conformal field theory onto a
homogeneous one involves a Schwarzian term~\cite{Gawedzki2018,Moosavi2024},
which has been used to describe nonequilibrium dynamics but not interpreted
as a contribution to the Casimir energy.
Curvature-induced vacuum energies have been studied for time-dependent
analogue spacetimes~\cite{Bermond2024Ring}, in thermal and Floquet
settings~\cite{Bermond2024SciPost,Lapierre2020}, and, very recently, for the
local energy density of an inhomogeneous spin chain at finite
temperature~\cite{Braccia2026}. Analogue Casimir forces mediated by the
phonon vacuum of superfluids have likewise been considered in flat
acoustic metrics~\cite{Roberts2005,Marino2017,Fujii2022}.
Whether emergent spacetime curvature leaves a distinct, and possibly sign-changing, signature in the Casimir energy of a lattice system has therefore remained an open question. 
An additional natural question is
whether such a signature is robust against the microscopic effects that inevitably distinguish an analogue vacuum from a relativistic one.

\begin{figure}[h]
    \hspace{-0.1cm}\includegraphics[scale=1.12]{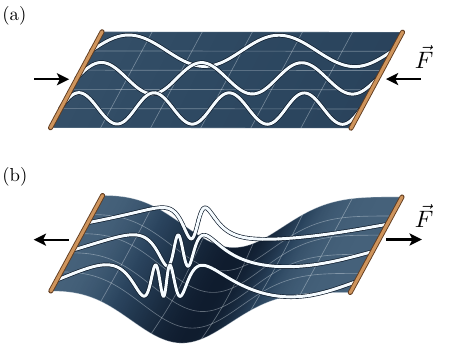}
    \caption{\label{fig:FigIntro} Schematic representation of the Casimir effect in (a) flat (b) curved spacetime. Vacuum fluctuations (represented by the white curves) in a confined space give rise to a force $\vec{F}$ between the boundaries. By altering the structure of the quantum vacuum and its fluctuations, spacetime curvature drastically modifies the Casimir effect. In some cases, the sign of the Casimir force is even flipped. }
\end{figure}

In this work, we address these questions by revisiting the Casimir effect in
static curved spacetimes, see Fig.~\ref{fig:FigIntro}. 
On the technical side, we derive predictions from field theory calculations using the trace anomaly, following the route of
Ref.~\cite{Setare2001}, and confront them to
exact lattice calculations. We show that a nontrivial velocity profile of the
low-energy excitations, engineered through spatially modulated hopping
amplitudes, induces an effective spacetime curvature. As a consequence, the
universal finite-size corrections to the ground-state energy of the lattice
model map onto the Casimir energy of the corresponding curved-spacetime
field theory. 
Compared to the flat case, this energy acquires an additional
contribution set by the curvature, which competes with the
optical-length contribution identified in Ref.~\cite{Mula2021} and can
reverse the sign of the Casimir energy. 
Since it involves only the central charge and the velocity profile, this prediction
applies to any one-dimensional analogue vacuum with a spatially modulated
propagation speed.
Unlike previously proposed
mechanisms for Casimir repulsion, which rely on modifying the geometry or the
intrinsic properties of the system, this sign change is controlled solely by
the spatial frequency of the modulation.

To establish this prediction quantitatively, we turn to lattice models, which
we use as minimal and fully controlled realizations of an analogue vacuum.
Free fermions hopping on a chain with a modulated hopping amplitude offer a
pedagogical setting where the analogue metric is set directly by the
microscopic couplings, and where the ground-state energy can be computed
exactly for large systems. Crucially, the lattice provides an explicit
ultraviolet regularization of the curved-spacetime field theory, with both nonlinear
dispersion and a finite bandwidth, as is the case for any analogue vacuum. We find an 
excellent agreement between field-theory predictions and lattice
calculations, even for small systems:  this shows that the curvature-induced
Casimir energy is indeed universal and insensitive to this UV regularization. We further
confirm its universality in an interacting, non-integrable model with bosonic
low-energy excitations, the inhomogeneous $J_1$--$J_2$ spin chain, as well as
in quasi-one-dimensional geometries and for open boundaries.

\subsection{Main results and organization of the paper}

The main results of this paper are the following.
\begin{enumerate}[label=(\roman*)]
\item We establish a quantitative correspondence between the finite-size
  ground-state energy of inhomogeneous lattice models and the Casimir energy
  of massless fields in an analogue $(1+1)$-dimensional curved spacetime.
  For free fermions hopping on a ring with a spatially modulated hopping
  amplitude, the lattice Casimir energy is accurately predicted by
  curved-spacetime quantum field theory, even for chains of only a few tens
  of sites.
\item We show that the curvature-induced contribution, which originates from
  the trace anomaly, can drastically modify the Casimir energy. Whenever the
  homogeneous Casimir energy is positive, increasing the spatial frequency of
  the modulation reverses its sign, providing a mechanism to tune the nature
  of the Casimir force (Fig.~\ref{fig:FigIntro}). The special case of a
  sine-square deformation, for which the ground-state energy coincides with
  that of the homogeneous system~\cite{Hikihara2011,Katsura2012}, is
  recovered as an exact cancellation between the optical-length and
  curvature contributions.
\item We demonstrate the robustness of this correspondence for
  quasi-one-dimensional systems, for open boundary conditions, and for an
  interacting, non-integrable lattice model, the inhomogeneous $J_1$--$J_2$
  spin chain.
\end{enumerate}

The paper is organized as follows. 
In Sec.~\ref{sec:HomogeneousCasimir}, we review how the Casimir effect can be probed 
in condensed matter using a minimal model of fermions hopping on a finite one-dimensional chain, and relate the lattice Casimir energy to its continuum counterpart. 
In Sec.~\ref{sec:InhomogeneousCasimir}, we introduce a spatial modulation of the hopping amplitude and show that it
can reverse the sign of the Casimir energy. 
In Sec.~\ref{sec:AnalogueGravity}, we
derive the low-energy theory of the inhomogeneous model, a theory of massless
Dirac fermions in curved spacetime, compute its Casimir energy using the trace
anomaly, and compare it with the lattice results. 
The sign change  of the Casimir energy in the lattice system is then understood as a consequence of the 
interplay between geometry and analogue spacetime curvature. 
In Sec.~\ref{sec:Extensions}, we extend the analysis to quasi-one-dimensional
systems, open boundaries and interacting models. We discuss the experimental
relevance of our results in Sec.~\ref{sec:Discussion}.

\section{Lattice Casimir effect in homogeneous systems}
\label{sec:HomogeneousCasimir}

In a condensed matter context, the existence of a Casimir effect is a non-trivial matter, since these systems are typically non-relativistic at the microscopic level. Nevertheless, relativistic behavior often arises as an effective low-energy description. Prominent examples include graphene in two dimensions \cite{Novoselov2005} and Weyl semimetals in three dimensions \cite{Wan2011}. 
From this perspective, dimension one is very special because gapless one-dimensional systems are generically described by Luttinger liquid theory, an effective relativistic theory of a massless bosonic field \cite{Haldane_1981}. For these systems, general CFT arguments imply the existence of a Casimir effect \cite{di1997conformal}. In this section, we 
study in detail a minimal lattice model of fermions with nearest neighbor hopping, whose low-energy description is a relativistic quantum field theory of massless particles. 
In analogy with results known from relativistic quantum field theory, we discuss how a lattice Casimir energy can be defined.

\subsection{Continuum Casimir effect in quantum field theory}
\label{subsec:CasimirEffectQFT}

We begin the discussion with a brief review of the continuum Casimir effect in the quantum field theory of massless relativistic fermions in flat spacetime. Despite being usually discussed in the context of electromagnetic fields, the ingredients giving rise to the Casimir effect are generic features of any relativistic massless quantum field theory. Therefore, the Casimir effect also arises in other massless relativistic field theories, such as the Dirac theory of massless electrons, despite the very different nature of bosonic and fermionic vacua. \cite{AMBJORN19831}.

The underlying mechanism giving rise to the Casimir effect is the following: whenever a quantum field is globally constrained (\textit{e.g.} by boundary conditions), the spectrum of its allowed modes is modified, inducing a shift in the vacuum energy of the system. For a massless quantum field, this energy shift is precisely the Casimir energy. 
The scaling of the Casimir energy with the system size can be inferred from dimensional analysis: for a massless theory in $d$ spatial dimensions, confined in a space of length $L$, the Casimir energy scales as $E_{\mathrm{Cas}} \propto L^{-d}$. The corresponding Casimir force is then $F_{\mathrm{Cas}} = -\partial_L E_{\mathrm{Cas}} \propto L^{-(d+1)}$.

To illustrate the appearance of this non-zero vacuum energy, we focus the discussion on massless Dirac fermions in a $(1+1)$-dimensional spacetime, where the spatial direction $x$ is finite, of length $L$. The Hamiltonian of the system is the Dirac Hamiltonian
\begin{equation}
\label{eq:DiracHamiltonian}
    \hat{H}_\text{D} = \frac{i}{2}\hbar v_F \int_0^L \dd x \,
    \hat{\Psi}^\dagger(x)\, \sigma_z\overset{\leftrightarrow}{\partial_x}\hat{\Psi}(x),
\end{equation}
where the symmetrized derivative is $f\overset{\leftrightarrow}{\partial_x}g = f\partial_x g - g\partial_x f$. The fields $\hat{\Psi}, \hat{\Psi}^\dagger$ are quantized spinor field operators, obeying the equal-time canonical anticommutation relations
\begin{equation}
\begin{aligned}
    \{\hat{\Psi}_\alpha(t, x), \hat{\Psi}_\beta^\dagger(t, y)\} &= \delta_{\alpha\beta}\delta(x-y) \\
    \{\hat{\Psi}_\alpha^{\dagger}(t, x), \hat{\Psi}_\beta^{\dagger}(t, y)\} &= \{\hat{\Psi}_\alpha(t, x), \hat{\Psi}_\beta(t, y)\} =  0,
\end{aligned}
\end{equation}
and obeying periodic boundary conditions 
\begin{equation}
\label{eq:PBC}
    \hat{\Psi}(x+L) = \hat{\Psi}(x), \quad \hat{\Psi}^\dagger(x+L) =  \hat{\Psi}^\dagger(x).
\end{equation}
The spinor field components represent left- and right-moving massless fermions
\begin{equation}
\label{eq:Spinor_LeftRight}
    \hat{\Psi}(x) = \begin{pmatrix}
        \hat{\psi}_L(x)\\
        \hat{\psi}_R(x)
    \end{pmatrix}.
\end{equation}
The Fermi velocity $v_F$ in the Hamiltonian \eqref{eq:DiracHamiltonian} plays the role of an effective speed of light. At this stage, the choice of periodic boundary conditions \eqref{eq:PBC} is for convenience, as translational invariance of the system is preserved, making the scaling of the vacuum energy more straightforward to capture.

A careful calculation of the vacuum energy of the system \eqref{eq:DiracHamiltonian}-\eqref{eq:PBC} yields (Appendix \ref{app:AppendixCasFlatSpacetime}) 
\begin{equation}
\label{eq:CasimirEnergyDiracFermionsPBC}
    E_{\mathrm{Cas}} = \frac{\pi \hbar v_F}{3L}.
\end{equation}
The existence of a non-zero vacuum energy \eqref{eq:CasimirEnergyDiracFermionsPBC} can be traced back to the confinement of the system to a finite size ring, and to the quantum nature of the fermionic vacuum. It is therefore interpreted as a Casimir energy.  Importantly, when periodic boundary conditions are imposed, $E_\text{Cas}>0$. However, it is well-known that the sign of the Casimir energy explicitly depends on the choice of boundary conditions \cite{asorey2013attractive}. This is studied in detail in Appendix \ref{app:AppendixCasFlatSpacetime}, where twisted and open boundary conditions are imposed on Dirac fields.  

It will be convenient to introduce the geometric time scale $\tau_0 = L/v_F$ to rewrite the Casimir energy as 
\begin{equation}
\label{eq:CasimirEnergyDiracFermionsPBCTime}
   E_{\mathrm{Cas}} = \frac{\pi \hbar}{3\tau_0}.
\end{equation}
The time $\tau_0$ corresponds to the time required for massless excitations to complete a round trip along the ring of length $L$.

\subsection{Low-energy description of a 1D tight-binding model}

\begin{figure}[h]
    \hspace{-0.1cm}\includegraphics[scale=1.12]{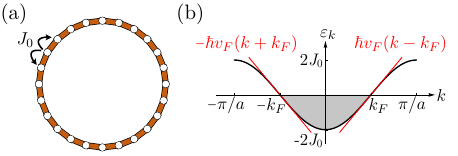}
    \caption{\label{fig:FigSec2} (a) Fermions hopping on a lattice with periodic boundary conditions. Only nearest-neighbor hopping is allowed with  hopping amplitude $J_0$. (b) Dispersion relation of the homogeneous tight-binding model. The gray shaded area indicates the Fermi sea. Near $\pm k_F$, the dispersion relation is approximately linear.}
\end{figure}

The low-energy excitations of gapless one-dimensional fermions are described by a Dirac theory of massless relativistic electrons in $(1+1)$-dimensions \cite{Giamarchi2004}. 
In this subsection, we introduce a minimal model in which such a low-energy description arises.
We consider a minimal model of free spinless fermions hopping on a one-dimensional lattice with nearest-neighbor hopping. The $j$-th lattice site is located at $x_j = ja$ where $a$ is the lattice spacing. Periodic boundary conditions are imposed, so that the lattice forms a ring of length $L = Na$, where $N$ is the number of sites (Fig. \ref{fig:FigSec2}(a)). The dynamics of electrons on the lattice is governed by the Hamiltonian 
\begin{equation}
\label{eq:HomogeneousTB}
    \hat{H}_0 = -J_0 \sum_{j=1}^{N} \left(\hat{c}^\dagger_j \hat{c}_{j+1} + \hat{c}^\dagger_{j+1} \hat{c}_j \right),
\end{equation}
where $J_0>0$ is the hopping amplitude and $\hat{c}_j$ ($\hat{c}^\dagger_j$) annihilates (creates) a fermion on site $j$. The fermionic operators satisfy the canonical anticommutation relations
\begin{equation}
    \{\hat{c}_j, \hat{c}^\dagger_{j'}\} = \delta_{jj'}, \quad 
    \{\hat{c}_{j}, \hat{c}_{j'}\} = \{\hat{c}^\dagger_{j}, \hat{c}^\dagger_{j'}\} = 0,
\end{equation}
together with periodic boundary conditions
\begin{equation}
    \label{eq:PBCLatticeOperators}
    \hat{c}_{N+1}^{(\dagger)} = \hat{c}_1^{(\dagger)}.
\end{equation} 

Since the Hamiltonian \eqref{eq:HomogeneousTB} is invariant under lattice translations, it is diagonalized using a discrete Fourier transform $\hat{c}_j = N^{-1/2} \sum_{k} e^{ikx_j} \hat{c}_k$, where the momentum $k$ is constrained by the boundary conditions \eqref{eq:PBCLatticeOperators}
\begin{equation*}
    k = \frac{2\pi m}{L}.
\end{equation*}
Here, $m$ is an integer, which can take $N$ different values. In this basis, the Hamiltonian reads
\begin{equation}
    \hat{H}_0 = \sum_{k \in \text{1BZ}} \varepsilon_k~\hat{c}^\dagger_k \hat{c}_k,
\label{eq:GroundState}
\end{equation}
where the dispersion relation is given by $\varepsilon_k = -2 J_0 \cos(ka)$, and the first Brillouin zone (1BZ) is the interval $[-\pi/a, \pi/a]$ (Fig \ref{fig:FigSec2}(b)). 

The dispersion relation $\varepsilon_k$ vanishes at the two Fermi points $\pm k_F = \pm \pi/2a$. At zero chemical potential, the many-body ground state $\ket{\Omega_0}$ is obtained by filling all negative-energy single-particle states, yielding
\begin{equation}
\label{eq:HomogeneousGS}
    \ket{\Omega_0} = \prod_{|k|\leq k_F} \hat{c}^\dagger_{k} \ket{0},
\end{equation}
where $\ket{0}$ is the vacuum state. Close to the two Fermi points, the dispersion is approximately linear
\begin{equation}
\label{eq:LinearDispersionRelation}
    \varepsilon(\pm k_F + q) \simeq \pm \hbar v_F q,
\end{equation}
for $|q|\ll k_F$. This spectrum has the same form as that of massless relativistic Dirac fermions in one spatial dimension. 
The low-energy excitations near $\pm k_F$ correspond to left- and right-moving fermions with velocity
\begin{equation}
\label{eq:FermiVelocity}
    v_{F} = \dfrac{2J_0 a}{\hbar}.
\end{equation}
Consequently, the dynamics of these low-energy modes is effectively captured by the $(1+1)$-dimensional Dirac Hamiltonian \eqref{eq:DiracHamiltonian}. In this description, the left- and right-moving components $\hat{\psi}_{L/R}$ of the spinor field $\hat{\Psi}$ in eq. \eqref{eq:Spinor_LeftRight} arise from the slowly varying components of the lattice operators around $\pm k_F$:
\begin{equation}
\label{eq:slowmodes}
    \hat{c}_j\approx e^{ik_Fx_j}\sqrt{a} \ \hat{\psi}_R(x_j)+e^{-ik_Fx_j}\sqrt{a} \ \hat{\psi}_L(x_j).
\end{equation}
Within this low-energy description, the filled Fermi sea plays the role of an \emph{analogue fermionic vacuum}.

We note in passing that the boundary conditions imposed on the low-energy field operators $\hat{\psi}_{L/R}$ are not, in general, identical to those of the original lattice fermions. Indeed, the periodic boundary conditions imposed on lattice operators \eqref{eq:PBCLatticeOperators} imply
\begin{equation}
\label{eq:LowEnergyFieldsBC}
\begin{aligned}
    e^{ik_FL} \hat{\psi}_R(x+L) &= \hat{\psi}_R(x),\\
    e^{-ik_FL} \hat{\psi}_L(x+L) &= \hat{\psi}_L(x).
\end{aligned}
\end{equation}
In the present case, $k_Fa = \pi/2$, so that $e^{\pm ik_FL} = e^{\pm i\frac{\pi}{2}N}$, and the boundary conditions of the low-energy fields therefore depend explicitly on $N \ \mathrm{mod} \ 4$. For example, the low-energy fields satisfy periodic boundary conditions when $N = 4p$, and antiperiodic boundary conditions when $N = 4p+2$. 
The consequences of \eqref{eq:LowEnergyFieldsBC} on the lattice Casimir energy are discussed in Appendix \ref{app:DetailsHTBM}.

\subsection{Lattice Casimir effect in homogeneous systems}
\label{sec:HomogeneousLatticeCasimir} 

Unlike massless relativistic quantum field theories, the microscopic lattice model possesses an intrinsic UV length scale set 
by the lattice spacing $a$, and its ground state is a filled Fermi sea rather than a fermionic vacuum. Nevertheless, as
discussed above, an analogue fermionic vacuum emerges in the low-energy description of the lattice model \eqref{eq:HomogeneousTB}. In light of the discussion in Sec.~\ref{subsec:CasimirEffectQFT}, it is  natural to investigate
whether a lattice counterpart of the Casimir effect can be identified, and how the corresponding Casimir energy is defined.

The ground-state energy $E_0$ of the one-dimensional homogeneous tight-binding model contains an extensive bulk contribution $E_{\rm b}$ as well as finite-size corrections. 
A natural definition of the lattice Casimir energy $E_\text{Cas}$ identifies with its quantum-field-theory counterpart. We therefore define it as the
leading finite-size correction to the ground-state energy. In the present one-dimensional critical system, this contribution scales as $E_\text{Cas}\sim 1/L$. Previous works
\cite{Ishikawa2020,Mandlecha2022} adopt an alternative definition of the lattice Casimir energy, by including the subleading, nonuniversal lattice corrections.  
As we show below, these subleading corrections are already negligible for system sizes of a few tens of lattice spacings. Therefore, in practice, the two definitions coincide and we will use both interchangeably.

Let us illustrate how to identify this lattice Casimir energy for the one-dimensional tight-binding model \eqref{eq:HomogeneousTB}. We restrict our analysis to $N\in4\mathbb{N}$, so that the low-energy field  satisfies periodic boundary conditions \eqref{eq:LowEnergyFieldsBC}. The energy $E_0=\bra{\Omega_0}\hat{H}_0\ket{\Omega_0}$ of the ground state \eqref{eq:HomogeneousGS} is computed exactly in Appendix~\ref{app:DetailsHTBM}. 
The leading finite-size correction to the extensive bulk
contribution $E_\text{b}=-2J_0N/\pi$ is 
\begin{equation}
    E_\text{Cas}(L) = \dfrac{\pi \hbar v_F}{3L},
\end{equation}
with $\hbar v_F=2J_0a$ and $L=Na$. 
It precisely matches the Casimir energy of the low-energy Dirac description
\eqref{eq:CasimirEnergyDiracFermionsPBC}, and therefore identifies with the lattice Casimir energy. 
This identification confirms the interpretation of the filled Fermi sea as an analogue fermionic vacuum for low energy excitations. 
The notion of lattice Casimir energy as defined in this paragraph extends naturally to other boundary conditions, such as twisted boundary conditions (Appendix \ref{app:DetailsHTBM}), and open boundary conditions (Section \ref{sec:Extensions}).

\section{Lattice Casimir effect in spatially modulated systems}
\label{sec:InhomogeneousCasimir}

In this section, we study how the lattice Casimir energy is modified when a slowly-varying modulation of the nearest-neighbor hopping amplitude is introduced. We show that the notion of lattice Casimir energy is still well-defined in that case, and that the inhomogeneity can change the sign of the lattice Casimir energy.

\subsection{The inhomogeneous tight-binding model}

\begin{figure}[h]
    \hspace{-0.1cm}\includegraphics[scale=1.3]{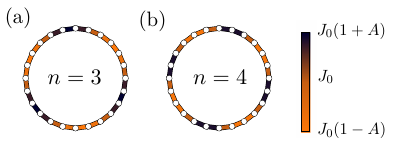}
    \caption{\label{fig:FigSec3A} Inhomogeneous tight-binding model for the hopping function \eqref{eq:HoppingSingleFourierMode}. (a) $n = 3$, (b) $n = 4$.}
\end{figure}

The homogeneous model \eqref{eq:HomogeneousTB} is extended by introducing a position-dependent hopping amplitude $J_0\to J(x_j) = J_0 f(x_j)$, where $f$ is a function satisfying periodic boundary conditions. The hopping function $f$ is a strictly positive function, slowly varying on the scale of the lattice spacing $a$, namely, $|f(x_{j+1})-f(x_j)|/f(x_j) \ll 1$, to ensure that the system remains critical. Over length scales larger than $a$,  however, it may vary appreciably, and the resulting inhomogeneity cannot be treated as a perturbation. While all conclusions discussed below remain valid for a generic slowly varying periodic hopping function, for illustrative purposes, we focus the discussion on a single Fourier mode, indexed by an integer $n$,
\begin{equation}
\label{eq:HoppingSingleFourierMode}
    f_n(x_j) = 1 + A \sin\!\left(2\pi n \dfrac{x_j}{L}\right),
\end{equation}
with $0\leq A<1$. The Hamiltonian describing the dynamics of fermions on the inhomogeneous lattice is thus given by
\begin{equation}
\label{eq:InhomogeneousTB}
    \hat{H}_n = -J_0\sum_{j=1}^N f_n(x_j) \left(\hat{c}^\dagger_j \hat{c}_{j+1}+ \hat{c}^\dagger_{j+1}\hat{c}_j\right),
\end{equation}
where periodic boundary conditions are imposed on lattice operators \eqref{eq:PBCLatticeOperators} (see Fig.~\ref{fig:FigSec3A}). The case $n = 0$ corresponds to the homogeneous Hamiltonian \eqref{eq:HomogeneousTB} studied earlier. In what follows, we work with $N\in 4\mathbb{N}$ unless specified otherwise.  

\subsection{Lattice Casimir energy}

\begin{figure}[h]
    \hspace{-0.1cm}\includegraphics[scale=0.66]{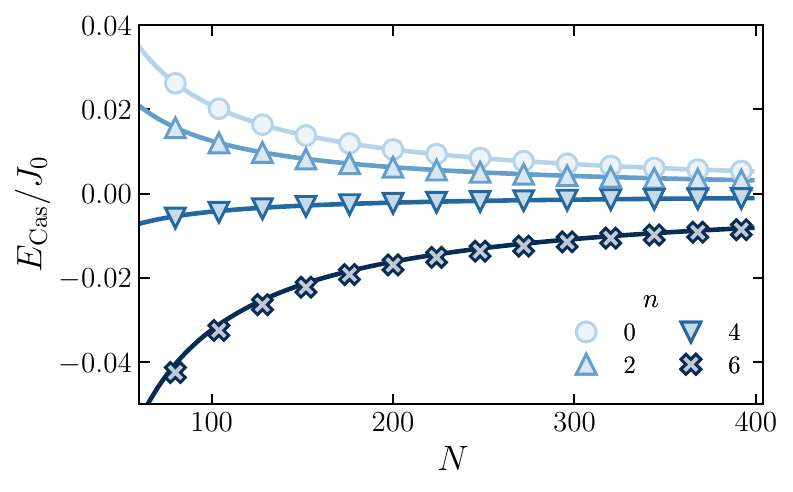}
    \caption{\label{fig:FigSec3B} $E_\text{Cas}$ as a function of  the system size $N$ for the hopping function 
    \eqref{eq:HoppingSingleFourierMode}, with $A = 1/2$, and for various values of the modulation index $n$. Circles, triangles, inverted triangles and crosses show the lattice Casimir energies obtained numerically, while plain curves show the curved-spacetime quantum field theory prediction \eqref{eq:VacuumEnergyCurvedSpacetime}.}
\end{figure}

Despite its apparent simplicity, the Hamiltonian \eqref{eq:InhomogeneousTB} cannot be diagonalized analytically in general. We therefore resort to numerical diagonalization to compute the ground-state energy of the system, $E_0$. 
The lattice Casimir energy is computed by removing the extensive contribution from $E_0$, obtained through a numerical fit.
The result is shown in Fig.~\ref{fig:FigSec3B} as a function of the system size for various values of the modulation index $n$. The most remarkable feature of the inhomogeneous model \eqref{eq:InhomogeneousTB} is the fact that the lattice Casimir energy exhibits a sign change as the spatial frequency of the modulation is increased.

Over the past years, significant attention has been devoted to understanding the conditions under which the Casimir force can change sign. While the original prediction by Casimir for two neutral, perfectly conducting plates in vacuum yields an attractive force, theoretical and experimental studies have explored a variety of mechanisms that could lead to a repulsive force. These include modifying the medium between the interacting objects \cite{dzyaloshinskii1992general, Munday2009}, modifying the electric and magnetic properties of the plates \cite{boyer1974van}, engineering the geometry of the interacting bodies \cite{levin2010casimir}, using Chern insulators as plates \cite{rodriguez2014repulsive}, employing chiral metamaterials \cite{jiang2019chiral}, or, as discussed previously, changing the boundary conditions \cite{asorey2013attractive}. In all these cases, the sign of the Casimir force is modified by changing either the geometric or intrinsic properties of the medium.

The mechanism underlying the sign change of $E_\text{Cas}$ in the inhomogeneous model \eqref{eq:InhomogeneousTB} is conceptually distinct from those enumerated previously: neither the geometry nor the intrinsic properties of the system are altered in any way. The sign change arises from  tuning the spatial modulation of the hopping amplitude $J_0 f_n(x_j)$. This makes the inhomogeneous tight-binding model a platform in which the sign of the Casimir force can be controlled externally.

\section{Analogue gravity formulation}
\label{sec:AnalogueGravity}

In this section, we show that the origin of lattice Casimir energy $E_\text{Cas}$ and its sign change can be understood within the framework of curved spacetime quantum field theory. 
We claim that the dominant finite-size correction to the lattice ground-state energy is  universal, and is interpreted as a lattice realization of a curved spacetime Casimir effect.

\subsection{Emergence of a curved spacetime}
\label{Sec:EmergenceCurvedST}

\begin{figure}[h]
    \hspace{-0.2cm}\includegraphics[scale=1.4]{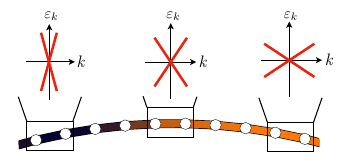}
    \caption{\label{fig:FigSec4_1} Local low-energy spectrum of the inhomogeneous tight-binding model \eqref{eq:InhomogeneousTB} at different lattice sites. This illustrates the position dependence of the velocity of low-energy excitations.}
\end{figure}

The hopping function $f_n(x_j)$ in the inhomogeneous tight-binding Hamiltonian \eqref{eq:InhomogeneousTB} being slowly varying on the lattice scale  $a$, a low-energy theory can be derived. This is done by realizing that, over a region of several lattice sites, the system is approximately homogeneous, with an effective constant hopping amplitude. In this approximation, the energy spectrum near the Fermi points remains linear, but acquires a position-dependent slope (see Fig.~\ref{fig:FigSec4_1}). This reflects the emergence of a local Fermi velocity that depends on position along the chain as
\begin{equation}
    v_{F}(x) = v_Ff(x),
\end{equation}
where $v_F$ is the Fermi velocity of the homogeneous system given in Eq.~\eqref{eq:FermiVelocity}. Therefore, the modulation of the hopping amplitude results in a modulation of the velocity of low-energy excitations. 
Consequently, the low-energy theory of the inhomogeneous tight-binding model is a Dirac Hamiltonian for massless fermions with a position-dependent velocity. 
Equivalently, these fermions can be described as propagating in a curved $(1+1)$-dimensional spacetime with
\begin{equation}
\label{eq:ITBMMetric}
    \dd s^2 = g_{\mu\nu}\dd x^\mu \dd x^\nu = v_F(x)^2\dd t^2 - \dd x^2,
\end{equation}
and periodic boundary conditions on the space direction. The equivalence between the two descriptions is established in Appendix \ref{app:DiracFermionsCurvedSpacetime}. The ground-state of the inhomogeneous tight-binding model \eqref{eq:InhomogeneousTB} thus realizes an analogue of the quantum vacuum of massless Dirac fermions in curved spacetime. 
We stress that the curvature of this analogue spacetime is fully determined by the spatial profile of the hopping function $J(x)$.

\subsection{Curvature-induced correction to the Casimir energy}
\label{subsec:AnomalousEquations}
 
The vacuum energy of the low-energy theory is encoded in the vacuum expectation value of the energy-momentum tensor, $\langle \hat T^{\mu\nu}(x)\rangle$. In $(1+1)$-dimensions, the so-called Ward identities provide a sufficient number of independent equations to determine all four components of the energy-momentum tensor, up to constants fixed by the nature of the quantum field and boundary conditions \cite{bertlmann2000anomalies}. We therefore solve the four Ward identities
\begin{subequations}
\label{eq:AnomalousWardIdentities}
    \begin{align}
        \langle\hat{T}^{\mu\nu}(x)\rangle &= \langle \hat{T}^{\nu\mu}(x) \rangle \label{eq:AWI1}, \\
        \nabla_\mu \langle \hat{T}^{\mu\nu}(x)\rangle &= 0 \label{eq:AWI2}, \\
        \langle \hat{T}^{\mu}{}_\mu(x)\rangle &= \frac{\hbar v_{F}}{24\pi}\mathcal{R}(x), \label{eq:AWI3}
    \end{align}
\end{subequations}
where $\nabla_\mu$ is the Levi-Civita connection, $\langle\hat{T}^{\mu\nu}\rangle$ denotes the vacuum expectation value of the energy-momentum tensor and $\mathcal{R}$ is the curvature scalar (Appendices \ref{app:DiracFermionsCurvedSpacetime} and \ref{App:AnomalousWardIdentities}). The first two equations \eqref{eq:AWI1} and \eqref{eq:AWI2} transcribe the Lorentz- and coordinate-invariance of the curved spacetime Dirac Hamiltonian, and the third equation \eqref{eq:AWI3} is the manifestation of the so-called trace anomaly, which signals the breakdown of the Weyl symmetry (corresponding to a local scale invariance) at the quantum level~\cite{Capper1974}.

Solving the Ward identities \eqref{eq:AnomalousWardIdentities}, as detailed in Appendix \ref{App:AnomalousWardIdentities}, we identify the Casimir energy for the metric \eqref{eq:ITBMMetric} as 
\begin{equation}
\label{eq:VacuumEnergyCurvedSpacetime}
    E_{\text{Cas}} \equiv \int_0^L \dd x \ \sqrt{-g}\langle \hat{T}^0{}_0(x)\rangle \\
    =2\pi \hbar \left[\dfrac{1}{6\tau_1}-\dfrac{1}{\tau_2}\right],
\end{equation}
where two time scales are introduced 
\begin{subequations}
\label{eq:CasimirTimescales}
    \begin{align}
    \dfrac{1}{\tau_1} & =  \frac{1}{L}\left(\int_{0}^1 \dfrac{\dd u}{v_F(u)}\right)^{-1} \label{eq:tau1} \\
    \dfrac{1}{\tau_2} &= \dfrac{1}{48\pi^2 L}\int_0^1 \frac{\mathrm{d}u}{v_{F}(u)}\left(\frac{\mathrm{d} v_{F}(u)}{\mathrm{d}u}\right)^2, \label{eq:tau2}
    \end{align}
\end{subequations}
and $u = x/L$ is the dimensionless space coordinate.

A comparison of Eq.~\eqref{eq:VacuumEnergyCurvedSpacetime} with Eq.~\eqref{eq:CasimirEnergyDiracFermionsPBCTime} shows that the first term is the direct extension of the flat spacetime Casimir energy. 
The optical time $\tau_1$ therefore represents the time taken for massless low-energy excitations to complete one revolution around the ring in a spacetime with metric \eqref{eq:ITBMMetric}. The second term however has no flat spacetime (or homogeneous) counterpart, as it originates from the trace anomaly, and therefore, the presence of an analogue spacetime curvature. Importantly, it does not depend on boundary conditions, and is always negative. 

The scaling of the Casimir energy \eqref{eq:VacuumEnergyCurvedSpacetime} as a function of the system size $L$ for various values of $n$ is shown in Fig.~\ref{fig:FigSec3B}, and is compared to the lattice Casimir energy. We observe that the curved spacetime quantum field theory prediction is in excellent agreement with lattice calculations, capturing the sign change of the lattice Casimir energy. Strikingly, even for a few tens of lattice sites, the agreement between the low-energy and lattice theories remains remarkably good.

Equation \eqref{eq:VacuumEnergyCurvedSpacetime} allows us to understand the origin of the sign change of the Casimir energy: when the curvature-induced timescale $\tau_{2}$ becomes sufficiently small compared to the geometric time scale set by boundary conditions $\tau_1$, the vacuum energy is dominated by the anomalous curvature contribution. The sign change of the lattice Casimir energy in the inhomogeneous model thus emerges from the competition between two distinct geometric effects: the spatial confinement imposed by the boundary conditions, and the effective spacetime curvature induced by the inhomogeneity.

Finally, we emphasize that the derivation of the curvature-induced contribution proportional to $1/\tau_2$ in \eqref{eq:VacuumEnergyCurvedSpacetime} relies only on the Lorentz, Weyl and coordinate invariance of the low-energy theory. We therefore expect an analogous contribution to arise in any system whose effective low-energy description exhibits these symmetries.

\section{Beyond the Minimal Model}
\label{sec:Extensions}

We have demonstrated the existence of a lattice Casimir effect in a minimal lattice model of free fermions with spatial modulation of hoppings. We now discuss the universality of this effect by considering higher-dimensional geometries, different boundary conditions, and the effect of interactions.

\subsection{Quasi-1D systems}
\label{sec:Graphene}

\begin{figure}
    \hspace{-0.2cm}\includegraphics[scale=1.17]{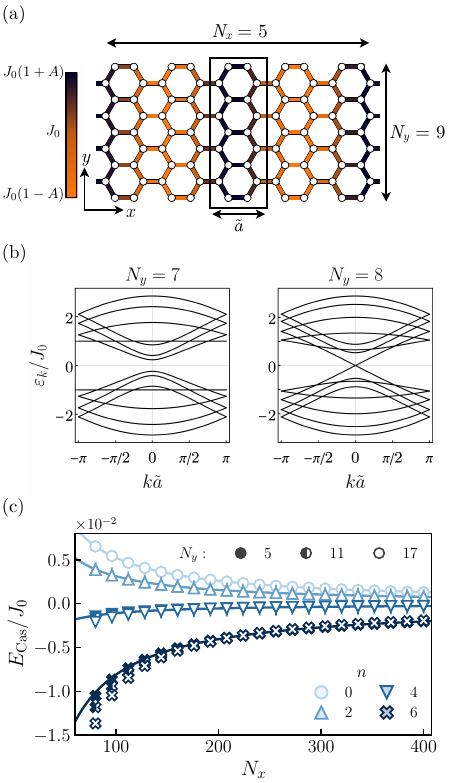}
    \caption{\label{fig:SecV1} (a) Inhomogeneous graphene nanoribbon with armchair boundary conditions on the $y$-direction, and periodic boundary conditions on the $x$-direction. The nanoribbon consists of $N_x$ cells of period $\tilde{a}$ in the $x$-direction and $N_y$ atomic layers along the transverse $y$-direction. The elementary cell is highlighted by the black rectangle. The configuration shown corresponds to $N_x = 5$ and $N_y = 9$. (b) Band structure for the homogeneous graphene nanoribbon when $N_y = 7$ (gapped) or $N_y = 8$ (gapless). (c) Casimir energy of the inhomogeneous graphene nanoribbon when $N_y = 3m+2$, with $m\in \{1, 3, 5\}$, and for various modulations $n$. Solid curves show the curved spacetime quantum field theory predictions, while circles, triangles, inverted triangles and crosses show the numerically computed lattice Casimir energy.}
\end{figure}

So far we have focused on strictly one–dimensional systems. The question we now address is whether the previous results can be extended to higher-dimensional systems. For this purpose, graphene nanoribbons provide a particularly interesting platform. Graphene is a two–dimensional honeycomb lattice of carbon atoms. It is described at low-energy by a massless Dirac Hamiltonian in flat $(2+1)$-dimensional spacetime \cite{CastroNeto2009}. When the system is finite in the transverse ($y$) direction, while remaining translationally invariant along the longitudinal ($x$) direction, it is called a graphene nanoribbon (Fig.~\ref{fig:SecV1}(a)). 

The confinement in the transverse direction gives rise to a set of one-dimensional bands, labeled by the transverse momentum. For armchair graphene nanoribbons, within the nearest-neighbor tight-binding approximation, one of these bands crosses the Dirac point for particular values of $N_y$, so that the spectrum remains gapless \cite{Nakada1996} (Fig.~\ref{fig:SecV1}(b)). This happens when $N_y = 3m+2$, with $m\in \mathbb{N}$. In this regime the low-energy excitations are effectively described by massless Dirac fermions propagating along the longitudinal ribbon direction. Graphene nanoribbons can therefore be regarded as quasi–one–dimensional systems: although they originate from a two–dimensional material, their low-energy physics is governed by one-dimensional gapless modes. This makes graphene nanoribbons a particularly interesting setting in which the one–dimensional field–theoretical description developed in the previous sections can be tested.

To this end, we introduce a slowly varying inhomogeneity along the longitudinal direction $x$ of the armchair ribbon (Fig. \ref{fig:SecV1}(a)) and study the lattice Casimir energy within a nearest-neighbor tight-binding approximation, as detailed in Appendix \ref{app:GrapheneNanoribbons}. Provided that this variation occurs on length scales much larger than the lattice spacing, the continuum approximation is expected to hold.  As a consequence, by the same arguments as in Sec.~\ref{Sec:EmergenceCurvedST}, we expect that the dynamics of low–energy excitations are described by massless Dirac fermions propagating in an effective $(1+1)$-dimensional curved spacetime, where the emergent metric is given by \eqref{eq:ITBMMetric}, independently of the value of $N_y = 3m+2$.

It is important to stress that, in graphene nanoribbons, the low-energy excitations are located near $k_F =  0$. Therefore, as deduced from Eq.~\eqref{eq:LowEnergyFieldsBC}, the boundary conditions of the low-energy fields are always periodic boundary conditions, no matter the multiplicity of $N_x$.  As a consequence, the Casimir energy predicted by quantum field theory in curved spacetime is given by Eq.~\eqref{eq:VacuumEnergyCurvedSpacetime}. A sign change of the latter is therefore expected as the modulation frequency increases, independently of $N_y$. These predictions are compared to numerical calculations of the lattice Casimir energy in Fig.~\ref{fig:SecV1}(c). We find an excellent agreement between the curved spacetime quantum field theory prediction and the lattice Casimir effect, for various values of $N_y$. Importantly, the sign change of the lattice Casimir energy is indeed observed.

\subsection{Open boundary conditions}

In its original discussion, Casimir considered a system confined by physical boundaries \cite{Casimir1948}. However, for simplicity, the systems studied so far have been subjected to periodic boundary conditions along the longitudinal direction. 
It is therefore natural to extend our analysis to open systems. To illustrate this, we consider an inhomogeneous tight-binding model on an open chain, assuming the inhomogeneity function $f_n$ is a smooth function of $x/L$. The results discussed here apply equally to graphene nanoribbons with open boundary conditions along the longitudinal direction.

In the lattice formulation, open boundary conditions are implemented by imposing $\hat{c}^{(\dagger)}_{N+1} = \hat{c}^{(\dagger)}_0 = 0$ in the Hamiltonian \eqref{eq:InhomogeneousTB}. The set of allowed modes for a field satisfying open boundary conditions differs from the one obtained with periodic boundary conditions. Consequently, the Casimir energy of an open system is expected to be modified. We argue in Appendix \ref{App:AnomalousWardIdentities} that, for massless Dirac fermions in an open (1+1)-dimensional curved spacetime with metric \eqref{eq:ITBMMetric}, the Casimir energy is given by 
\begin{equation}
\label{eq:CasimirOBCCurvedSpacetime}
    E_\text{Cas} = -2\pi \hbar\left[\dfrac{1}{48\tau_1}+\dfrac{1}{\tau_2}\right].
\end{equation}
The change of prefactor for this first contribution compared to \eqref{eq:CasimirEnergyDiracFermionsPBC} originates from the change of boundary conditions. Importantly, the Casimir energy is strictly negative, in contrast to the periodic case. Therefore, no sign change is expected to occur whenever the modulation frequency is increased.

\begin{figure}[h]
    \hspace{-0.2cm}\includegraphics[scale=1.19]{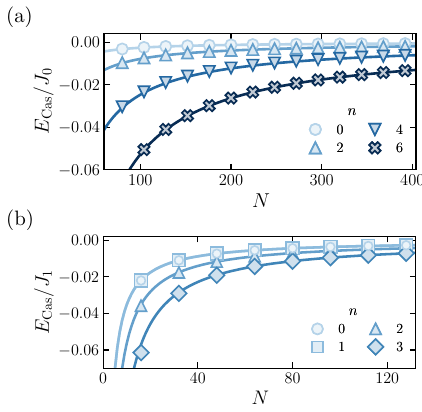}
    \caption{\label{fig:FigSecV23} (a) Casimir energy of the 1D inhomogeneous tight-binding model subjected to open boundary conditions as a function of the system size. Solid curves show the curved spacetime quantum field theory predictions, while circles, triangles, inverted triangles and crosses show the numerically computed lattice Casimir energy. (b) Casimir energy of the inhomogeneous zigzag spin chain as a function of the system size. Solid curves show the curved spacetime quantum field theory predictions, while circles, squares, triangles and diamonds show the numerically computed lattice Casimir energy.}
\end{figure}

The lattice Casimir energy for the inhomogeneous open system is numerically computed for the hopping function \eqref{eq:HoppingSingleFourierMode}, and is compared with the curved-spacetime quantum field theory prediction \eqref{eq:CasimirOBCCurvedSpacetime}. The results are presented in Fig.~\ref{fig:FigSecV23}(a). We find an excellent agreement between the lattice calculations and the continuum prediction. In particular, the lattice Casimir energy remains negative for all values of the spatial modulation frequency. Increasing the modulation frequency, or equivalently, increasing the analogue spacetime curvature, enhances the magnitude of the Casimir energy.

\subsection{Non-integrable interacting lattice models}
\label{sec:J1J2}

So far, we have restricted the discussion to non-interacting minimal models. 
However, the predictions derived above are expected to hold for a much broader class of one-dimensional gapless condensed matter systems. 
Their low-energy physics is generically described by Luttinger liquid theory~\cite{Haldane_1981,Giamarchi2004}, which is a relativistic field theory of a massless bosonic scalar field. This description applies to quantum spin chains
in their gapless phases~\cite{Stephan2011} irrespective of their integrability.
In the presence of smooth spatial inhomogeneities,
the Luttinger liquid theory can be extended to curved
spacetime~\cite{Allegra2016,Dubail2017a,Dubail2017b}.

To verify this claim, we study an inhomogeneous spin-chain model describing the dynamics of spin-$\frac{1}{2}$ operators placed on a one-dimensional lattice with nearest- and next-nearest-neighbor couplings
\begin{equation}
\label{eq:ZigzagSpinChain}
\begin{aligned}
    \hat{H} &= \sum_{j=1}^N \left[J_1f(x_j)\left(\hat{\vb{S}}_j\cdot\hat{\vb{S}}_{j+1}\right)_\Delta \right. \\
    &\hspace{2cm}\left. +J_2f(x_{j+1/2}) \left(\hat{\vb{S}}_j\cdot\hat{\vb{S}}_{j+2}\right)_\Delta\right].
\end{aligned}
\end{equation}
Here, $f(x_j)$ is the function that sets the inhomogeneity, $x_{j+1/2} = (j+1/2)a$, and $J_1, J_2$ are real coupling constants. We used the shorthand notation
\begin{equation}
    \left(\hat{\vb{S}}_i\cdot\hat{\vb{S}}_{j}\right)_\Delta := \frac{\hat{S}_i^+\hat{S}_j^-+ \hat{S}_i^-\hat{S}_j^+}{2}+ \Delta \hat{S}_i^z\hat{S}_j^z,
\end{equation}
where $\hat{S}_j^\pm = \hat{S}_j^x \pm i \hat{S}_j^y$ are the ladder operators at the lattice site $j$. 
A similar spatial modulation of the exchange couplings has been studied for the XXZ chain with nearest-neighbor interactions~\cite{Dubail2017b}, where it gives rise to a spatially varying velocity while leaving the Luttinger
parameter unchanged.
For simplicity, we impose periodic boundary conditions, and we restrict the discussion to $N\in 4\mathbb{N}$. Our approach also applies to open boundary conditions and
arbitrary system sizes, provided that the corresponding
boundary conditions are properly
taken into account.

When $f(x_j) = 1$, the model \eqref{eq:ZigzagSpinChain} is known as the zigzag chain, or $J_1$–$J_2$ chain. It reduces to the XXZ spin chain when $J_2 = 0$, but is not integrable for generic values of the couplings. The homogeneous zigzag spin chain has been studied extensively, exhibiting a rich phase diagram that depends on the ratio $J_2/J_1$ and the anisotropy parameter $\Delta$ 
\cite{NomuraOkamoto1993,HirataNomura2000,SommaAligia2001}. For our purpose, we focus on the region of the phase diagram characterized by the massless phase, which persists for $|\Delta|< 1$ and for values of $J_2/J_1$ below a critical value $J_{2,c}/J_1$. This critical value is not known in general, and depends on the value of the anisotropy parameter $\Delta$.

In the massless phase of the homogeneous $J_1$--$J_2$ chain, the dynamics of the low-energy excitations is captured by the Luttinger liquid Hamiltonian
\begin{equation}
    \hat{H}_\text{LL} = \frac{\hbar}{2 K}\int_0^L \dd x 
    \left[
        \frac{1}{v}(\partial_t\hat{\phi})^2 
        + v(\partial_x\hat{\phi})^2
    \right],
\end{equation}
which is completely determined by the Luttinger parameter $K$ and the propagation velocity of the excitations $v$. In general, due to the non-integrability of the model, these parameters must be determined numerically.

The inclusion of slowly varying couplings in the lattice model \eqref{eq:ZigzagSpinChain} is implemented in the low-energy theory by promoting the global velocity $v$ to a space-dependent quantity $v(x) = vf(x)$ while $K$ remains constant. This yields the Hamiltonian of a massless scalar field propagating in a $(1+1)$-dimensional curved spacetime,
\begin{equation}
    \hat{H}_\text{s} = \frac{\hbar v}{2}\int_0^L \dd x \,
    \sqrt{-g}\left(
        g^{00}(\partial_t\hat{\varphi})^2 
        - g^{11}(\partial_x\hat{\varphi})^2
    \right),
\end{equation}
where $\hat{\varphi}(x) = K^{-1/2}\hat{\phi}(x)$ is the canonically normalized scalar field. The corresponding effective metric is that of the inhomogeneous tight-binding model \eqref{eq:ITBMMetric}. As a consequence, the expression of the Casimir energy \eqref{eq:VacuumEnergyCurvedSpacetime} remains valid provided we replace $v_F(x) \to v(x)$, and the prefactor of the first contribution is changed from $1/6\to -1/12$. The last modification reflects the fact that we are now describing a scalar field theory with periodic boundary conditions, rather than a fermionic theory with periodic boundary conditions \cite{di1997conformal}. All in all, curved spacetime quantum field theory predicts that the Casimir energy of the system is 
\begin{equation}
    E_\text{Cas} = -2\pi\hbar \left[\dfrac{1}{12\tau_1} + \dfrac{1}{\tau_2}\right].
\end{equation}

We compare this prediction with numerical calculations of the Casimir energy obtained directly from the lattice Hamiltonian in Eq.~\eqref{eq:ZigzagSpinChain}, using the spatial modulation \eqref{eq:HoppingSingleFourierMode}. The ground-state energy is computed using density-matrix renormalization group (DMRG) methods~\cite{White1992,Schollwock2011}. The results are shown in Fig.~\ref{fig:FigSecV23}(b) for the parameters $\Delta = -0.3$  and $J_2/J_1 = 0.1$. For this choice of couplings, the velocity of massless excitations is $\hbar v/(J_1 a) \approx 0.67$.

We once again observe excellent agreement between the curved-spacetime quantum field theory prediction and the lattice calculation of the Casimir energy. The Casimir energy is negative for all values of $n$, and its magnitude increases with the frequency of the spatial modulation. Remarkably, quantum field theory provides an accurate prediction of the Casimir energy of the spin chain even for as few as $N=16$ lattice sites. This is surprising, since low-energy, long-wavelength effective descriptions are generally expected to become accurate only as one approaches the continuum limit.

Note that the Casimir energies  for $n=0$ and $n=1$  are identical. This is consistent with previous studies: the case $n=1$ corresponds to a sine-squared deformation of the homogeneous $J_1$--$J_2$ Hamiltonian, for which it has been shown that the ground-state energy coincides with that of the uniform system \cite{Hikihara2011,Katsura2012,Okunishi2016}.   Consequently, the Casimir contributions are the same in both cases. From the perspective of quantum field theory in curved spacetime, this constitutes a special case in which
\begin{equation}
    \frac{1}{12\tau_1}+\frac{1}{\tau_2} = \frac{1}{12\tau_0},
\end{equation}
where $\tau_0 = L/v$ is the time required for massless low-energy excitations in the homogeneous system to complete one revolution around a ring of length $L$. 

Finally, we expect that our approach can also be
applied to the computation of universal contributions
to the free energy of inhomogeneous two-dimensional
classical lattice models at criticality, such as the
Ising and six-vertex models, since they admit a similar
description in terms of conformal field theory in curved
space~\cite{Allegra2016,Stephan2026}.

\section{Discussion}
\label{sec:Discussion}

We have shown that the Casimir energy of an analogue vacuum whose excitations
propagate with a spatially varying velocity contains, in addition to a
flat-spacetime contribution, a
curvature-induced contribution originating from the trace anomaly. The two
contributions compete, and the sign of the Casimir energy can be reversed by
increasing the spatial frequency of the velocity modulation, without altering
either the geometry or the intrinsic properties of the system. Lattice
calculations for free fermions, quasi-one-dimensional systems, open chains and
the interacting $J_1$--$J_2$ chain agree quantitatively with these
predictions. We now discuss the scope of this result, its experimental
relevance, and its connections to other questions.

\subsection{Universality and its limits}

Any analogue vacuum differs from a relativistic one at short distances: the dispersion becomes nonlinear at wavelengths comparable to the lattice spacing in lattice systems or to the healing length in weakly interacting Bose gases.
The robustness of
low-energy predictions against these modifications is a recurring question in
analogue gravity, most prominently for the analogue Hawking
effect~\cite{Barcelo2011,Barcelo2026}. In the present case, the lattice
provides an explicit ultraviolet completion of the curved-spacetime field
theory, and the agreement we find with the field-theory prediction, already
for chains of $N\simeq16$ sites, shows that the curvature-induced Casimir
energy is insensitive to these details, provided the velocity varies slowly
on the scale of the microscopic cutoff. 

The results derived in this work are therefore universal in the sense that they are entirely determined by the low-energy continuum theory.  Although the structure of the analogue vacuum depends on the underlying microscopic system, the microscopic parameters enter the expression of the Casimir energy only through the local Fermi velocity $v_F(x) = f(x)v_F$. Once the latter is specified, the Casimir energy depends only on the boundary conditions imposed on the effective quantum fields. This dependence on the boundary conditions does not alter the universal nature of our result: as in the electromagnetic Casimir effect, different boundary conditions are understood as different constraints imposed on the physical system, rather than defining distinct vacua.

Our predictions are exact for $(1+1)$-dimensional conformal field theories,
for which the trace anomaly fully determines the curvature contribution. In
higher dimensions, the anomaly no longer fixes the Casimir energy by itself,
and our quasi-one-dimensional results constitute only a first step. Natural
candidates for an extension are Dirac materials with a position-dependent
Fermi velocity, such as strained graphene~\cite{deJuan2012}. Finally, our
results concern the ground state and require temperatures $k_BT\ll\hbar v/L$.
At higher temperature, the Casimir energy crosses over to its thermal
counterpart, and the curvature term is expected to connect to the anomalous
Tolman--Ehrenfest relation recently probed on a spin
chain~\cite{Braccia2026,Bermond2024SciPost}.

\subsection{Experimental relevance}

On a lattice, the ground-state energy is a sum of local terms,
$E_0=-J_0\sum_j f(x_j)\langle c_j^\dagger c_{j+1}+\mathrm{h.c.}\rangle$. 
These local terms are directly accessible through nearest-neighbor correlations, measured
in superconducting-qubit chains, and
quantum gas microscopy makes bond-resolved observables increasingly
accessible in optical lattices~\cite{GrossBakr2021}. In Appendix \ref{app:EnergyDensity}, we derive the signature of this curvature-induced Casimir effect in terms of energy densities. The Casimir energy is 
the $1/L$ correction to the energy: at half filling, their
ratio is of order $\pi^2/(3N^2)$, about $1.3\%$ for $N=16$, setting a minimal accuracy for the energy measurement. Alternatively, to extract this curved spacetime contribution to the Casimir energy, we propose the following practical protocol. It consists of comparing the energies of two modulated
chains with the same amplitude $A$ but different
nonzero modulation harmonics $n$ and $m$. The differential measurement $E_0(n)-E_0(m)$ thus eliminates
both the extensive and the optical-length contributions which are independent of $n$. 

The two contributions can moreover be separated experimentally. The
flat-spacetime contribution depends on the boundary conditions, and hence on
a twist or a magnetic flux threading a ring, whereas the curvature-induced
contribution is local and insensitive to them. The flux dependence of the
ground-state energy, or equivalently the level
spacing of low-energy excitations, thus measures the optical length alone,
and the curvature contribution follows by subtraction from the total energy.

Finally, a Casimir \emph{force} requires a movable boundary. A natural
realization is a mobile impurity or barrier embedded in the inhomogeneous
medium: its energy then depends on its position through the curvature
contribution, resulting in a force that could be detected through its
displacement, in the spirit of phonon-mediated Casimir interactions between
impurities in quantum liquids~\cite{Recati2005,Schecter2014,Marino2017,%
Fujii2022}.

Superconducting-qubit chains with tunable couplers appear as the most
immediate candidates: position-dependent couplings have already been used to
emulate curved spacetimes in chains of ten qubits~\cite{Shi2023}, a size for
which our field-theory predictions are already accurate. The main challenge
is the adiabatic preparation of the ground state at an effective temperature
well below the finite-size gap $\sim J_0/N$. Ultracold fermions in optical
lattices, with hopping amplitudes modulated by projected potentials and
read out by quantum gas microscopy~\cite{GrossBakr2021}, offer larger systems.

Beyond lattices, one-dimensional Bose gases realize Luttinger liquids with a
velocity set by the density profile~\cite{Tajik2023}, a genuine phonon
vacuum in which the condition $k_BT\ll\hbar v/L$ is, however, demanding.
Finally, since the Casimir energy of free fermions is entirely determined by
the single-particle spectrum, classical wave platforms such as photonic
lattices~\cite{Wang2020NSR} or electrical circuits give access to the
spectral structure underlying our predictions, although not to the
many-body vacuum itself.

\begin{acknowledgments}
We thank A. Khvalyuk for insightful discussions. This work has been supported by the French National Agency for Research (ANR) within the project PROCURPHY ANR-23-CE300051-02.
\end{acknowledgments}

\bibliography{biblio}

@article{Eggert1992,
  author = {Eggert, Sebastian and Affleck, Ian},
  title = {Magnetic impurities in half-integer-spin
           Heisenberg antiferromagnetic chains},
  journal = {Phys. Rev. B},
  volume = {46},
  pages = {10866--10883},
  year = {1992},
  doi = {10.1103/PhysRevB.46.10866}
}

@article{Allegra2016,
  author  = {Allegra, N. and Dubail, J. and
             St{\'e}phan, J.-M. and Viti, J.},
  title   = {Inhomogeneous field theory inside
             the arctic circle},
  journal = {J. Stat. Mech.},
  volume  = {2016},
  pages   = {053108},
  year    = {2016},
  doi     = {10.1088/1742-5468/2016/05/053108},
  eprint  = {1512.02872},
  archivePrefix = {arXiv}
}

@article{Stephan2026,
  author  = {St{\'e}phan, J.-M.},
  title   = {Two dimensional inhomogeneous classical
             systems at criticality},
  journal = {arXiv preprint arXiv:2608.02903},
  year    = {2026},
  eprint  = {2608.02903},
  archivePrefix = {arXiv},
  primaryClass = {cond-mat.stat-mech}
}

@article{White1992,
  author  = {White, S. R.},
  title   = {Density matrix formulation for quantum
             renormalization groups},
  journal = {Phys. Rev. Lett.},
  volume  = {69},
  pages   = {2863--2866},
  year    = {1992},
  doi     = {10.1103/PhysRevLett.69.2863}
}

@article{Schollwock2011,
  author  = {Schollw{\"o}ck, U.},
  title   = {The density-matrix renormalization group
             in the age of matrix product states},
  journal = {Ann. Phys.},
  volume  = {326},
  pages   = {96--192},
  year    = {2011},
  doi     = {10.1016/j.aop.2010.09.012},
  eprint  = {1008.3477},
  archivePrefix = {arXiv}
}

@article{Dubail2017a,
  author  = {Dubail, J. and St{\'e}phan, J.-M. and
             Viti, J. and Calabrese, P.},
  title   = {Conformal Field Theory for Inhomogeneous
             One-dimensional Quantum Systems: the Example
             of Non-Interacting {F}ermi Gases},
  journal = {SciPost Phys.},
  volume  = {2},
  pages   = {002},
  year    = {2017},
  doi     = {10.21468/SciPostPhys.2.1.002}
}

@article{Dubail2017b,
  author  = {Dubail, J. and St{\'e}phan, J.-M. and
             Calabrese, P.},
  title   = {Emergence of curved light-cones in a class
             of inhomogeneous {Luttinger} liquids},
  journal = {SciPost Phys.},
  volume  = {3},
  pages   = {019},
  year    = {2017},
  doi     = {10.21468/SciPostPhys.3.3.019}
}

@article{Stephan2011,
  author  = {St{\'e}phan, J.-M. and Misguich, G. and
             Pasquier, V.},
  title   = {Phase transition in the {R}{\'e}nyi-{Shannon}
             entropy of {Luttinger} liquids},
  journal = {Phys. Rev. B},
  volume  = {84},
  pages   = {195128},
  year    = {2011},
  doi     = {10.1103/PhysRevB.84.195128}
}

@article{NomuraOkamoto1993,
  author  = {Nomura, K. and Okamoto, K.},
  title   = {Phase Diagram of {$S=1/2$} Antiferromagnetic {XXZ} Chain
             with Next-Nearest-Neighbor Interactions},
  journal = {J. Phys. Soc. Jpn.},
  volume  = {62},
  pages   = {1123},
  year    = {1993},
  doi     = {10.1143/JPSJ.62.1123}
}

@article{HirataNomura2000,
  author  = {Hirata, S. and Nomura, K.},
  title   = {Phase diagram of {$S=1/2$} {XXZ} chain
             with next-nearest-neighbor interaction},
  journal = {Phys. Rev. B},
  volume  = {61},
  pages   = {9453},
  year    = {2000},
  doi     = {10.1103/PhysRevB.61.9453}
}

@article{SommaAligia2001,
  author  = {Somma, R. D. and Aligia, A. A.},
  title   = {Phase diagram of the {XXZ} chain
             with next-nearest-neighbor interactions},
  journal = {Phys. Rev. B},
  volume  = {64},
  pages   = {024410},
  year    = {2001},
  doi     = {10.1103/PhysRevB.64.024410}
}

@book{Giamarchi2004,
  author    = {Giamarchi, Thierry},
  title     = {Quantum Physics in One Dimension},
  publisher = {Oxford University Press},
  address   = {Oxford},
  year      = {2004},
  doi       = {10.1093/acprof:oso/9780198525004.001.0001}
}

@article{Katsura2012,
  author  = {Katsura, Hosho},
  title   = {Sine-square deformation of solvable spin chains and conformal field theories},
  journal = {J. Phys. A: Math. Theor.},
  volume  = {45},
  number  = {11},
  pages   = {115003},
  year    = {2012},
  doi     = {10.1088/1751-8113/45/11/115003}
}

@article{GrossBakr2021,
  author  = {Gross, Christian and Bakr, Waseem S.},
  title   = {Quantum gas microscopy for single atom and spin detection},
  journal = {Nature Physics},
  year    = {2021},
  volume  = {17},
  number  = {12},
  pages   = {1316--1323},
  doi     = {10.1038/s41567-021-01370-5},
  url     = {https://doi.org/10.1038/s41567-021-01370-5}
}

@article{Ishikawa2020,
title = {Casimir effect for lattice fermions},
journal = {Phys. Lett.~B},
volume = {809},
pages = {135713},
year = {2020},
issn = {0370-2693},
doi = {https://doi.org/10.1016/j.physletb.2020.135713},
url = {https://www.sciencedirect.com/science/article/pii/S0370269320305165},
author = {Tsutomu Ishikawa and Katsumasa Nakayama and Kei Suzuki}
}

@book{bertlmann2000anomalies,
  title={Anomalies in quantum field theory},
  author={Bertlmann, Reinhold A},
  volume={91},
  year={2000},
  doi={10.1093/acprof:oso/9780198507628.001.0001},
  publisher={Oxford university press}
}

@article{boyer1974van,
  title={Van der {Waals} forces and zero-point energy for dielectric and permeable materials},
  author={Boyer, Timothy H},
  journal={Phys. Rev. A},
  volume={9},
  number={5},
  pages={2078},
  year={1974},
  doi = {10.1103/PhysRevA.9.2078},
  publisher={APS}
}

@article{rodriguez2014repulsive,
  title={Repulsive {Casimir} effect with {Chern} insulators},
  author = {Rodriguez-Lopez, Pablo and Grushin, Adolfo G.},
  journal = {Phys. Rev. Lett.},
  volume = {112},
  issue = {5},
  pages = {056804},
  numpages = {5},
  year = {2014},
  month = {Feb},
  publisher = {American Physical Society},
  doi = {10.1103/PhysRevLett.112.056804},
  url = {https://link.aps.org/doi/10.1103/PhysRevLett.112.056804}
}

@article{levin2010casimir,
  title={Casimir repulsion between metallic objects in vacuum},
  author = {Levin, Michael and McCauley, Alexander P. and Rodriguez, Alejandro W. and Reid, M. T. Homer and Johnson, Steven G.},
  journal = {Phys. Rev. Lett.},
  volume = {105},
  issue = {9},
  pages = {090403},
  numpages = {4},
  year = {2010},
  month = {Aug},
  publisher = {American Physical Society},
  doi = {10.1103/PhysRevLett.105.090403},
  url = {https://link.aps.org/doi/10.1103/PhysRevLett.105.090403}
}

@incollection{dzyaloshinskii1992general,
  title={The general theory of van der Waals forces},
  author={Dzyaloshinskii, Igor E and Lifshitz, Efrat M and Pitaevskii, Lev P and Priestley, MG and others},
  booktitle={Perspectives in Theoretical Physics},
  pages={443--492},
  year={1992},
  publisher={Elsevier}
}

@article{jiang2019chiral,
  title={Chiral {Casimir} forces: Repulsive, enhanced, tunable},
  author = {Jiang, Qing-Dong and Wilczek, Frank},
  journal = {Phys. Rev. B},
  volume = {99},
  issue = {12},
  pages = {125403},
  numpages = {10},
  year = {2019},
  month = {Mar},
  publisher = {American Physical Society},
  doi = {10.1103/PhysRevB.99.125403},
  url = {https://link.aps.org/doi/10.1103/PhysRevB.99.125403}
}

@article{asorey2013attractive,
  title={Attractive and repulsive {Casimir} vacuum energy with general boundary conditions},
  author={Asorey, M and Mu\~noz-Casta\~neda, JM},
  journal={Nucl. Phys. B},
  volume={874},
  number={3},
  pages={852--876},
  year={2013},
  doi = {10.1016/j.nuclphysb.2013.06.014},
  publisher={Elsevier}
}

@article{CastroNeto2009,
  title = {The electronic properties of graphene},
  author = {Castro Neto, A. H. and Guinea, F. and Peres, N. M. R. and Novoselov, K. S. and Geim, A. K.},
  journal = {Rev. Mod. Phys.},
  volume = {81},
  issue = {1},
  pages = {109--162},
  numpages = {0},
  year = {2009},
  month = {Jan},
  publisher = {American Physical Society},
  doi = {10.1103/RevModPhys.81.109},
  url = {https://link.aps.org/doi/10.1103/RevModPhys.81.109}
}

@article{Nakada1996,
  title = {Edge state in graphene ribbons: Nanometer size effect and edge shape dependence},
  author = {Nakada, Kyoko and Fujita, Mitsutaka and Dresselhaus, Gene and Dresselhaus, Mildred S.},
  journal = {Phys. Rev. B},
  volume = {54},
  issue = {24},
  pages = {17954--17961},
  numpages = {0},
  year = {1996},
  month = {Dec},
  publisher = {American Physical Society},
  doi = {10.1103/PhysRevB.54.17954},
  url = {https://link.aps.org/doi/10.1103/PhysRevB.54.17954}
}

@book{Parker_Toms_2009, place={Cambridge}, series={Cambridge Monographs on Mathematical Physics}, title={Quantum Field Theory in Curved Spacetime: Quantized Fields and Gravity}, publisher={Cambridge University Press}, author={Parker, Leonard and Toms, David}, year={2009}, collection={Cambridge Monographs on Mathematical Physics}, doi={10.1017/CBO9780511813924} }

@article{Mula2021,
  title = {Casimir forces on deformed fermionic chains},
  author = {Mula, B. and Santalla, Silvia N. and Rodr\'{\i}guez-Laguna, Javier},
  journal = {Phys. Rev. Res.},
  volume = {3},
  issue = {1},
  pages = {013062},
  numpages = {9},
  year = {2021},
  month = {Jan},
  publisher = {American Physical Society},
  doi = {10.1103/PhysRevResearch.3.013062},
  url = {https://link.aps.org/doi/10.1103/PhysRevResearch.3.013062}
}

@article{Brevik2000,
  title = {Dynamical {Casimir} effect and quantum cosmology},
  author = {Brevik, I. and Milton, K. A. and Odintsov, S. D. and Osetrin, K. E.},
  journal = {Phys. Rev. D},
  volume = {62},
  issue = {6},
  pages = {064005},
  numpages = {8},
  year = {2000},
  month = {Jul},
  publisher = {American Physical Society},
  doi = {10.1103/PhysRevD.62.064005},
  url = {https://link.aps.org/doi/10.1103/PhysRevD.62.064005}
}

@book{nakahara2018geometry,
  title={Geometry, topology and physics},
  author={Nakahara, Mikio},
  year={2018},
  publisher={CRC press}
}

@article{Bezerra2017,
author = {Bezerra, V. B. and Cunha, M. S. and Freitas, L. F. F. and Muniz, C. R. and Tahim, M. O.},
title = {Casimir effect in the {Kerr} spacetime with quintessence},
journal = {Mod. Phys. Lett. A},
volume = {32},
number = {01},
pages = {1750005},
year = {2017},
doi = {10.1142/S0217732317500055},
URL = {https://doi.org/10.1142/S0217732317500055},
archivePrefix = {arXiv},
primaryClass = {hep-th},
eprint = {1609.07921}
}

@article{Saharian2011,
author = {Saharian, A. A.},
title = {Casimir effect in de {Sitter} spacetime},
journal = {Int. J. Mod. Phys. A},
volume = {26},
number = {22},
pages = {3833-3844},
year = {2011},
doi = {10.1142/S0217751X11054292},
URL = {https://doi.org/10.1142/S0217751X11054292},
archivePrefix = {arXiv},
primaryClass = {hep-th},
eprint = {1106.1873}
}

@article{Lamoreaux1997,
  title = {Demonstration of the {Casimir} Force in the 0.6 to $6\ensuremath{\mu}m$ Range},
  author = {Lamoreaux, S. K.},
  journal = {Phys. Rev. Lett.},
  volume = {78},
  issue = {1},
  pages = {5--8},
  numpages = {0},
  year = {1997},
  month = {Jan},
  publisher = {American Physical Society},
  doi = {10.1103/PhysRevLett.78.5},
  url = {https://link.aps.org/doi/10.1103/PhysRevLett.78.5}
}

@article{AMBJORN19831,
title = {Properties of the vacuum. {I}. {Mechanical} and thermodynamic},
journal = {Annals of Physics},
volume = {147},
number = {1},
pages = {1-32},
year = {1983},
issn = {0003-4916},
doi = {https://doi.org/10.1016/0003-4916(83)90065-9},
url = {https://www.sciencedirect.com/science/article/pii/0003491683900659},
author = {Jan Ambjørn and Stephen Wolfram}
}

@article{Dowker1976,
doi = {10.1088/0305-4470/9/4/009},
url = {https://doi.org/10.1088/0305-4470/9/4/009},
year = {1976},
month = {apr},
publisher = {},
volume = {9},
number = {4},
pages = {535},
author = {J S Dowker and R Critchley},
title = {Covariant {Casimir} calculations},
journal = {J. Phys. A: Math. Gen.}
}

@article{Haldane_1981,
doi = {10.1088/0022-3719/14/19/010},
url = {https://doi.org/10.1088/0022-3719/14/19/010},
year = {1981},
month = {jul},
publisher = {},
volume = {14},
number = {19},
pages = {2585},
author = {F D M Haldane},
title = {'{Luttinger} liquid theory' of one-dimensional quantum fluids. {I.} {P}roperties of the {Luttinger} model and their extension to the general {1D} interacting spinless {Fermi} gas},
journal = {J. Phys. C: Solid State Phys.}
}

@article{Mandlecha2022,
title = {Lattice fermionic {Casimir} effect in a slab bag and universality},
journal = {Phys. Lett. B},
volume = {835},
pages = {137558},
year = {2022},
issn = {0370-2693},
doi = {https://doi.org/10.1016/j.physletb.2022.137558},
url = {https://www.sciencedirect.com/science/article/pii/S037026932200692X},
author = {Yash V. Mandlecha and Rajiv V. Gavai}}

@Article{Hawking1975,
author={Hawking, S. W.},
title={Particle creation by black holes},
journal={Commun. Math. Phys.},
year={1975},
month={Aug},
day={01},
volume={43},
number={3},
pages={199-220},
issn={1432-0916},
doi={10.1007/BF02345020},
url={https://doi.org/10.1007/BF02345020}
}

@article{Christensen1977,
  title = {Trace anomalies and the {Hawking} effect},
  author = {Christensen, S. M. and Fulling, S. A.},
  journal = {Phys. Rev. D},
  volume = {15},
  issue = {8},
  pages = {2088--2104},
  numpages = {0},
  year = {1977},
  month = {Apr},
  publisher = {American Physical Society},
  doi = {10.1103/PhysRevD.15.2088},
  url = {https://link.aps.org/doi/10.1103/PhysRevD.15.2088}
}

@Article{Novoselov2005,
author={Novoselov, K. S.
and Geim, A. K.
and Morozov, S. V.
and Jiang, D.
and Katsnelson, M. I.
and Grigorieva, I. V.
and Dubonos, S. V.
and Firsov, A. A.},
title={Two-dimensional gas of massless {Dirac} fermions in graphene},
journal={Nature},
year={2005},
month={Nov},
day={01},
volume={438},
number={7065},
pages={197-200},
issn={1476-4687},
doi={10.1038/nature04233},
url={https://doi.org/10.1038/nature04233}
}

@article{Wan2011,
  title = {Topological semimetal and {Fermi}-arc surface states in the electronic structure of pyrochlore iridates},
  author = {Wan, Xiangang and Turner, Ari M. and Vishwanath, Ashvin and Savrasov, Sergey Y.},
  journal = {Phys. Rev. B},
  volume = {83},
  issue = {20},
  pages = {205101},
  numpages = {9},
  year = {2011},
  month = {May},
  publisher = {American Physical Society},
  doi = {10.1103/PhysRevB.83.205101},
  url = {https://link.aps.org/doi/10.1103/PhysRevB.83.205101}
}

@article{hofstadter1976,
  title = {Energy levels and wave functions of {Bloch} electrons in rational and irrational magnetic fields},
  author = {Hofstadter, Douglas R.},
  journal = {Phys. Rev. B},
  volume = {14},
  issue = {6},
  pages = {2239--2249},
  numpages = {0},
  year = {1976},
  month = {Sep},
  publisher = {American Physical Society},
  doi = {10.1103/PhysRevB.14.2239},
  url = {https://link.aps.org/doi/10.1103/PhysRevB.14.2239}
}

@Article{Capper1974,
author={Capper, D. M.
and Duff, M. J.},
title={Trace anomalies in dimensional regularization},
journal={Il Nuovo Cimento A (1965-1970)},
year={1974},
month={Sep},
day={01},
volume={23},
number={1},
pages={173-183},
issn={1826-9869},
doi={10.1007/BF02748300},
url={https://doi.org/10.1007/BF02748300}
}

@book{apostol2013introduction,
  title={Introduction to analytic number theory},
  author={Apostol, Tom M},
  year={2013},
  publisher={Springer Science \& Business Media}
}

@book{di1997conformal,
  title={Conformal field theory},
  author={Di Francesco, Philippe and Mathieu, Pierre and S{\'e}n{\'e}chal, David},
  volume={24},
  year={1997},
  publisher={Springer, New York}
}

@article{Sorge2005,
  author  = {Sorge, F.},
  title   = {Casimir effect in a weak gravitational field},
  journal = {Class. Quantum Grav.},
  volume  = {22},
  pages   = {5109--5119},
  year    = {2005},
  doi     = {10.1088/0264-9381/22/23/012}
}

@article{Fulling2007,
  author  = {Fulling, S. A. and Milton, K. A. and Parashar, P. and Romeo, A. and Shajesh, K. V. and Wagner, J.},
  title   = {How does {Casimir} energy fall?},
  journal = {Phys. Rev. D},
  volume  = {76},
  pages   = {025004},
  year    = {2007},
  doi     = {10.1103/PhysRevD.76.025004},
  eprint  = {hep-th/0702091}
}

@article{Sorge2019,
  author  = {Sorge, F. and Wilson, J. H.},
  title   = {Casimir effect in free fall towards a {Schwarzschild} black hole},
  journal = {Phys. Rev. D},
  volume  = {100},
  pages   = {105007},
  year    = {2019},
  doi     = {10.1103/PhysRevD.100.105007},
  eprint  = {1909.07357}
}

@article{Wilson2020,
  author  = {Wilson, J. H. and Sorge, F. and Fulling, S. A.},
  title   = {Tidal and nonequilibrium {Casimir} effects in free fall},
  journal = {Phys. Rev. D},
  volume  = {101},
  pages   = {065007},
  year    = {2020},
  doi     = {10.1103/PhysRevD.101.065007},
  eprint  = {1911.04492}
}

@article{Calloni2002,
  author  = {Calloni, E. and Di Fiore, L. and Esposito, G. and Milano, L. and Rosa, L.},
  title   = {Vacuum fluctuation force on a rigid {Casimir} cavity in a gravitational field},
  journal = {Phys. Lett. A},
  volume  = {297},
  pages   = {328--333},
  year    = {2002},
  doi     = {10.1016/S0375-9601(02)00445-0},
  eprint  = {quant-ph/0109091}
}

@article{Avino2020,
  author  = {Avino, S. and Calloni, E. and Caprara, S. and De Laurentis, M. and De Rosa, R. and others},
  title   = {Progress in a Vacuum Weight Search Experiment},
  journal = {Physics},
  volume  = {2},
  number  = {1},
  pages   = {1--13},
  year    = {2020},
  doi     = {10.3390/physics2010001}
}

@article{Mohideen1998,
  author  = {Mohideen, U. and Roy, A.},
  title   = {Precision Measurement of the {Casimir} Force from 0.1 to 0.9 $\mu$m},
  journal = {Phys. Rev. Lett.},
  volume  = {81},
  pages   = {4549--4552},
  year    = {1998},
  doi     = {10.1103/PhysRevLett.81.4549},
  eprint  = {physics/9805038}
}

@article{Bressi2002,
  author  = {Bressi, G. and Carugno, G. and Onofrio, R. and Ruoso, G.},
  title   = {Measurement of the {Casimir} Force between Parallel Metallic Surfaces},
  journal = {Phys. Rev. Lett.},
  volume  = {88},
  pages   = {041804},
  year    = {2002},
  doi     = {10.1103/PhysRevLett.88.041804},
  eprint  = {quant-ph/0203002}
}

@article{Decca2007,
  author  = {Decca, R. S. and L{\'o}pez, D. and Fischbach, E. and Klimchitskaya, G. L. and Krause, D. E. and Mostepanenko, V. M.},
  title   = {Tests of new physics from precise measurements of the {Casimir} pressure between two gold-coated plates},
  journal = {Phys. Rev. D},
  volume  = {75},
  pages   = {077101},
  year    = {2007},
  doi     = {10.1103/PhysRevD.75.077101},
  eprint  = {hep-ph/0703290}
}

@article{Klimchitskaya2009,
  author  = {Klimchitskaya, G. L. and Mohideen, U. and Mostepanenko, V. M.},
  title   = {The {Casimir} force between real materials: Experiment and theory},
  journal = {Rev. Mod. Phys.},
  volume  = {81},
  pages   = {1827--1885},
  year    = {2009},
  doi     = {10.1103/RevModPhys.81.1827},
  eprint  = {0902.4022}
}

@article{Woods2016,
  author  = {Woods, L. M. and Dalvit, D. A. R. and Tkatchenko, A. and Rodriguez-Lopez, P. and Rodriguez, A. W. and Podgornik, R.},
  title   = {Materials perspective on {Casimir} and van der {Waals} interactions},
  journal = {Rev. Mod. Phys.},
  volume  = {88},
  pages   = {045003},
  year    = {2016},
  doi     = {10.1103/RevModPhys.88.045003},
  eprint  = {1509.03338}
}

@article{Kardar1999,
  author  = {Kardar, M. and Golestanian, R.},
  title   = {The ``friction'' of vacuum, and other fluctuation-induced forces},
  journal = {Rev. Mod. Phys.},
  volume  = {71},
  pages   = {1233--1245},
  year    = {1999},
  doi     = {10.1103/RevModPhys.71.1233},
  eprint  = {cond-mat/9711071}
}

@article{Garcia1999,
  author  = {Garcia, R. and Chan, M. H. W.},
  title   = {Critical Fluctuation-Induced Thinning of $^4${He} Films near the Superfluid Transition},
  journal = {Phys. Rev. Lett.},
  volume  = {83},
  pages   = {1187--1190},
  year    = {1999},
  doi     = {10.1103/PhysRevLett.83.1187}
}

@article{Fukuto2005,
  author  = {Fukuto, M. and Yano, Y. F. and Pershan, P. S.},
  title   = {Critical {Casimir} Effect in Three-Dimensional {Ising} Systems: Measurements on Binary Wetting Films},
  journal = {Phys. Rev. Lett.},
  volume  = {94},
  pages   = {135702},
  year    = {2005},
  doi     = {10.1103/PhysRevLett.94.135702}
}

@article{Ganshin2006,
  author  = {Ganshin, A. and Scheidemantel, S. and Garcia, R. and Chan, M. H. W.},
  title   = {Critical {Casimir} Force in $^4${He} Films: Confirmation of Finite-Size Scaling},
  journal = {Phys. Rev. Lett.},
  volume  = {97},
  pages   = {075301},
  year    = {2006},
  doi     = {10.1103/PhysRevLett.97.075301},
  eprint  = {cond-mat/0605663}
}

@article{Hertlein2008,
  author  = {Hertlein, C. and Helden, L. and Gambassi, A. and Dietrich, S. and Bechinger, C.},
  title   = {Direct measurement of critical {Casimir} forces},
  journal = {Nature},
  volume  = {451},
  pages   = {172--175},
  year    = {2008},
  doi     = {10.1038/nature06443}
}

@article{Maciolek2018,
  author  = {Macio{\l}ek, A. and Dietrich, S.},
  title   = {Collective behavior of colloids due to critical {Casimir} interactions},
  journal = {Rev. Mod. Phys.},
  volume  = {90},
  pages   = {045001},
  year    = {2018},
  doi     = {10.1103/RevModPhys.90.045001},
  eprint  = {1712.06678}
}

@article{Roberts2005,
  author  = {Roberts, D. C. and Pomeau, Y.},
  title   = {Casimir-Like Force Arising from Quantum Fluctuations in a Slowly Moving Dilute {Bose-Einstein} Condensate},
  journal = {Phys. Rev. Lett.},
  volume  = {95},
  pages   = {145303},
  year    = {2005},
  doi     = {10.1103/PhysRevLett.95.145303},
  eprint  = {cond-mat/0503706}
}

@article{Recati2005,
  author  = {Recati, A. and Fuchs, J. N. and Pe{\c{c}}a, C. S. and Zwerger, W.},
  title   = {Casimir forces between defects in one-dimensional quantum liquids},
  journal = {Phys. Rev. A},
  volume  = {72},
  pages   = {023616},
  year    = {2005},
  doi     = {10.1103/PhysRevA.72.023616},
  eprint  = {cond-mat/0505420}
}

@article{Schecter2014,
  author  = {Schecter, M. and Kamenev, A.},
  title   = {Phonon-Mediated {Casimir} Interaction between Mobile Impurities in One-Dimensional Quantum Liquids},
  journal = {Phys. Rev. Lett.},
  volume  = {112},
  pages   = {155301},
  year    = {2014},
  doi     = {10.1103/PhysRevLett.112.155301},
  eprint  = {1307.4409}
}

@article{Marino2017,
  author  = {Marino, J. and Recati, A. and Carusotto, I.},
  title   = {Casimir Forces and Quantum Friction from {Ginzburg} Radiation in Atomic {Bose-Einstein} Condensates},
  journal = {Phys. Rev. Lett.},
  volume  = {118},
  pages   = {045301},
  year    = {2017},
  doi     = {10.1103/PhysRevLett.118.045301},
  eprint  = {1605.07642}
}

@article{Fujii2022,
  author  = {Fujii, K. and Hongo, M. and Enss, T.},
  title   = {Universal van der {Waals} Force between Heavy Polarons in Superfluids},
  journal = {Phys. Rev. Lett.},
  volume  = {129},
  pages   = {233401},
  year    = {2022},
  doi     = {10.1103/PhysRevLett.129.233401},
  eprint  = {2206.01048}
}

@article{Todoshchenko2024,
  author  = {Todoshchenko, I. and others},
  title   = {Quantum degeneracy in mesoscopic matter: {Casimir} effect and {Bose-Einstein} condensation},
  journal = {Phys. Rev. B},
  volume  = {109},
  pages   = {224519},
  year    = {2024},
  doi     = {10.1103/PhysRevB.109.224519},
  eprint  = {2402.12949}}

@article{Bermond2024SciPost,
  author  = {Bermond, B. and Chernodub, M. N. and Grushin, A. G. and Carpentier, D.},
  title   = {Anomalous {Luttinger} equivalence between temperature and curved spacetime: from black holes to thermal quenches},
  journal = {SciPost Phys.},
  volume  = {16},
  pages   = {084},
  year    = {2024},
  doi     = {10.21468/SciPostPhys.16.3.084},
  eprint  = {2206.08784}
}

@misc{Bermond2024Ring,
  author        = {Bermond, B. and Grushin, A. G. and Carpentier, D.},
  title         = {Anomalous {Casimir} effect in an expanding ring},
  year          = {2024},
  eprint        = {2402.08610},
  archivePrefix = {arXiv}
}

@article{Unruh1981,
  author  = {Unruh, W. G.},
  title   = {Experimental Black-Hole Evaporation?},
  journal = {Phys. Rev. Lett.},
  volume  = {46},
  pages   = {1351},
  year    = {1981},
  doi     = {10.1103/PhysRevLett.46.1351}
}

@article{Barcelo2011,
  author  = {Barcel{\'o}, C. and Liberati, S. and Visser, M.},
  title   = {Analogue Gravity},
  journal = {Living Rev. Relativ.},
  volume  = {14},
  pages   = {3},
  year    = {2011},
  doi     = {10.12942/lrr-2011-3},
  eprint  = {gr-qc/0505065}
}

@article{Barcelo2026,
  author  = {Barcel{\'o}, C. and Liberati, S. and Visser, M.},
  title   = {Analogue gravity},
  journal = {Living Rev. Relativ.},
  volume  = {29},
  pages   = {2},
  year    = {2026},
  doi     = {10.1007/s41114-026-00064-9}
}

@article{Carusotto2013,
  author  = {Carusotto, I. and Ciuti, C.},
  title   = {Quantum fluids of light},
  journal = {Rev. Mod. Phys.},
  volume  = {85},
  pages   = {299},
  year    = {2013},
  doi     = {10.1103/RevModPhys.85.299},
  eprint  = {1205.6500}
}

@article{Weinfurtner2011,
  author  = {Weinfurtner, S. and Tedford, E. W. and Penrice, M. C. J. and Unruh, W. G. and Lawrence, G. A.},
  title   = {Measurement of Stimulated {Hawking} Emission in an Analogue System},
  journal = {Phys. Rev. Lett.},
  volume  = {106},
  pages   = {021302},
  year    = {2011},
  doi     = {10.1103/PhysRevLett.106.021302},
  eprint  = {1008.1911}
}

@article{Steinhauer2016,
  author  = {Steinhauer, J.},
  title   = {Observation of quantum {Hawking} radiation and its entanglement in an analogue black hole},
  journal = {Nature Phys.},
  volume  = {12},
  pages   = {959--965},
  year    = {2016},
  doi     = {10.1038/nphys3863},
  eprint  = {1510.00621}
}

@article{Eckel2018,
  author  = {Eckel, S. and Kumar, A. and Jacobson, T. and Spielman, I. B. and Campbell, G. K.},
  title   = {A Rapidly Expanding {Bose-Einstein} Condensate: An Expanding Universe in the Lab},
  journal = {Phys. Rev. X},
  volume  = {8},
  pages   = {021021},
  year    = {2018},
  doi     = {10.1103/PhysRevX.8.021021},
  eprint  = {1710.05800}
}

@article{MunozdeNova2019,
  author  = {Mu{\~n}oz de Nova, J. R. and Golubkov, K. and Kolobov, V. I. and Steinhauer, J.},
  title   = {Observation of thermal {Hawking} radiation and its temperature in an analogue black hole},
  journal = {Nature},
  volume  = {569},
  pages   = {688--691},
  year    = {2019},
  doi     = {10.1038/s41586-019-1241-0},
  eprint  = {1809.00913}
}

@article{Viermann2022,
  author  = {Viermann, C. and Sparn, M. and Liebster, N. and Hans, M. and Kath, E. and Parra-L{\'o}pez, {\'A}. and Tolosa-Sime{\'o}n, M. and S{\'a}nchez-Kuntz, N. and Haas, T. and Strobel, H. and Floerchinger, S. and Oberthaler, M. K.},
  title   = {Quantum field simulator for dynamics in curved spacetime},
  journal = {Nature},
  volume  = {611},
  pages   = {260--264},
  year    = {2022},
  doi     = {10.1038/s41586-022-05313-9},
  eprint  = {2202.10399}
}

@article{Tajik2023,
  author  = {Tajik, M. and Gluza, M. and Sebe, N. and Sch{\"u}ttelkopf, P. and Cataldini, F. and Sabino, J. and M{\o}ller, F. and Ji, S.-C. and Erne, S. and Guarnieri, G. and Sotiriadis, S. and Eisert, J. and Schmiedmayer, J.},
  title   = {Experimental observation of curved light-cones in a quantum field simulator},
  journal = {Proc. Natl. Acad. Sci. USA},
  volume  = {120},
  pages   = {e2301287120},
  year    = {2023},
  doi     = {10.1073/pnas.2301287120},
  eprint  = {2209.09132}
}

@article{Svancara2024,
  author  = {{\v{S}}van{\v{c}}ara, P. and Smaniotto, P. and Solidoro, L. and MacDonald, J. F. and Patrick, S. and Gregory, R. and Barenghi, C. F. and Weinfurtner, S.},
  title   = {Rotating curved spacetime signatures from a giant quantum vortex},
  journal = {Nature},
  volume  = {628},
  pages   = {66--70},
  year    = {2024},
  doi     = {10.1038/s41586-024-07176-8},
  eprint  = {2308.10773}
}

@article{Sparn2024,
  author  = {Sparn, M. and Kath, E. and Liebster, N. and Duchene, J. and Schmidt, C. F. and Tolosa-Sime{\'o}n, M. and Parra-L{\'o}pez, {\'A}. and Floerchinger, S. and Strobel, H. and Oberthaler, M. K.},
  title   = {Experimental Particle Production in Time-Dependent Spacetimes: A One-Dimensional Scattering Problem},
  journal = {Phys. Rev. Lett.},
  volume  = {133},
  pages   = {260201},
  year    = {2024},
  doi     = {10.1103/PhysRevLett.133.260201},
  eprint  = {2412.18889}
}

@article{Falque2025,
  author  = {Falque, K. and Delhom, A. and Glorieux, Q. and Giacobino, E. and Bramati, A. and Jacquet, M. J.},
  title   = {Polariton Fluids as Quantum Field Theory Simulators on Tailored Curved Spacetimes},
  journal = {Phys. Rev. Lett.},
  volume  = {135},
  pages   = {023401},
  year    = {2025},
  doi     = {10.1103/t5dh-rx6w},
  eprint  = {2311.01392}
}

@article{Wilson2011,
  author  = {Wilson, C. M. and Johansson, G. and Pourkabirian, A. and Simoen, M. and Johansson, J. R. and Duty, T. and Nori, F. and Delsing, P.},
  title   = {Observation of the dynamical {Casimir} effect in a superconducting circuit},
  journal = {Nature},
  volume  = {479},
  pages   = {376--379},
  year    = {2011},
  doi     = {10.1038/nature10561},
  eprint  = {1105.4714}
}

@article{Lahteenmaki2013,
  author  = {L{\"a}hteenm{\"a}ki, P. and Paraoanu, G. S. and Hassel, J. and Hakonen, P. J.},
  title   = {Dynamical {Casimir} effect in a {Josephson} metamaterial},
  journal = {Proc. Natl. Acad. Sci. USA},
  volume  = {110},
  pages   = {4234},
  year    = {2013},
  doi     = {10.1073/pnas.1212705110},
  eprint  = {1111.5608}
}

@Article{Herzog2016,
author={Herzog, Christopher P.
and Huang, Kuo-Wei
and Jensen, Kristan},
title={Universal entanglement and boundary geometry in conformal field theory},
journal={Journal of High Energy Physics},
year={2016},
month={Jan},
day={27},
volume={2016},
number={1},
pages={162},
issn={1029-8479},
doi={10.1007/JHEP01(2016)162},
url={https://doi.org/10.1007/JHEP01(2016)162}
}

@article{Blote1986,
  author  = {Bl{\"o}te, H. W. J. and Cardy, J. L. and Nightingale, M. P.},
  title   = {Conformal invariance, the central charge, and universal finite-size amplitudes at criticality},
  journal = {Phys. Rev. Lett.},
  volume  = {56},
  pages   = {742--745},
  year    = {1986},
  doi     = {10.1103/PhysRevLett.56.742}
}

@article{Affleck1986,
  author  = {Affleck, I.},
  title   = {Universal term in the free energy at a critical point and the conformal anomaly},
  journal = {Phys. Rev. Lett.},
  volume  = {56},
  pages   = {746--748},
  year    = {1986},
  doi     = {10.1103/PhysRevLett.56.746}
}

@article{Setare2001,
  author  = {Setare, M. R.},
  title   = {The {Casimir} effect, {Hawking} radiation and the trace anomaly},
  journal = {Class. Quantum Grav.},
  volume  = {18},
  pages   = {2097--2103},
  year    = {2001},
  doi     = {10.1088/0264-9381/18/11/307},
  eprint  = {hep-th/0011198}
}

@article{Hikihara2011,
  author  = {Hikihara, T. and Nishino, T.},
  title   = {Connecting distant ends of one-dimensional critical systems by a sine-square deformation},
  journal = {Phys. Rev. B},
  volume  = {83},
  pages   = {060414(R)},
  year    = {2011},
  doi     = {10.1103/PhysRevB.83.060414},
  eprint  = {1012.0472}
}

@article{Okunishi2016,
  author  = {Okunishi, K.},
  title   = {Sine-square deformation and {M{\"o}bius} quantization of {2D} conformal field theory},
  journal = {Prog. Theor. Exp. Phys.},
  volume  = {2016},
  pages   = {063A02},
  year    = {2016},
  doi     = {10.1093/ptep/ptw060}
}

@article{Ramirez2014,
  author  = {Ram{\'i}rez, G. and Rodr{\'i}guez-Laguna, J. and Sierra, G.},
  title   = {From conformal to volume law for the entanglement entropy in exponentially deformed critical spin 1/2 chains},
  journal = {J. Stat. Mech.},
  pages   = {P10004},
  year    = {2014},
  doi     = {10.1088/1742-5468/2014/10/P10004},
  eprint  = {1407.3456}
}

@article{Ramirez2015,
  author  = {Ram{\'i}rez, G. and Rodr{\'i}guez-Laguna, J. and Sierra, G.},
  title   = {Entanglement over the rainbow},
  journal = {J. Stat. Mech.},
  pages   = {P06002},
  year    = {2015},
  doi     = {10.1088/1742-5468/2015/06/P06002},
  eprint  = {1503.02695}
}

@article{RodriguezLaguna2017Rainbow,
  author  = {Rodr{\'i}guez-Laguna, J. and Dubail, J. and Ram{\'i}rez, G. and Calabrese, P. and Sierra, G.},
  title   = {More on the rainbow chain: entanglement, space-time geometry and thermal states},
  journal = {J. Phys. A: Math. Theor.},
  volume  = {50},
  pages   = {164001},
  year    = {2017},
  doi     = {10.1088/1751-8121/aa6268},
  eprint  = {1611.08559}
}

@article{Gawedzki2018,
  author  = {Gaw{\k{e}}dzki, K. and Langmann, E. and Moosavi, P.},
  title   = {Finite-time universality in nonequilibrium {CFT}},
  journal = {J. Stat. Phys.},
  volume  = {172},
  pages   = {353--378},
  year    = {2018},
  doi     = {10.1007/s10955-018-2025-x},
  eprint  = {1712.00141}
}

@article{Moosavi2024,
  author  = {Moosavi, P.},
  title   = {Inhomogeneous conformal field theory out of equilibrium},
  journal = {Ann. Henri Poincar{\'e}},
  volume  = {25},
  pages   = {1083--1122},
  year    = {2024},
  doi     = {10.1007/s00023-021-01118-0},
  eprint  = {1912.04821}
}

@article{Lapierre2020,
  author  = {Lapierre, B. and Choo, K. and Tauber, C. and Tiwari, A. and Neupert, T. and Chitra, R.},
  title   = {Emergent black hole dynamics in critical {Floquet} systems},
  journal = {Phys. Rev. Research},
  volume  = {2},
  pages   = {023085},
  year    = {2020},
  doi     = {10.1103/PhysRevResearch.2.023085}
}

@misc{Braccia2026,
  author        = {Braccia, P. and Chernodub, M. N. and Palermo, A.},
  title         = {Exploring the anomalous {Tolman-Ehrenfest} law in 1+1 dimensional spin system},
  year          = {2026},
  eprint        = {2612.13507},
  archivePrefix = {arXiv}
}

@article{Boada2011,
  author  = {Boada, O. and Celi, A. and Latorre, J. I. and Lewenstein, M.},
  title   = {Dirac equation for cold atoms in artificial curved spacetimes},
  journal = {New J. Phys.},
  volume  = {13},
  pages   = {035002},
  year    = {2011},
  doi     = {10.1088/1367-2630/13/3/035002},
  eprint  = {1010.1716}
}

@article{RodriguezLaguna2017Unruh,
  author  = {Rodr{\'i}guez-Laguna, J. and Tarruell, L. and Lewenstein, M. and Celi, A.},
  title   = {Synthetic {Unruh} effect in cold atoms},
  journal = {Phys. Rev. A},
  volume  = {95},
  pages   = {013627},
  year    = {2017},
  doi     = {10.1103/PhysRevA.95.013627},
  eprint  = {1606.09505}
}

@article{Wang2020NSR,
  author  = {Wang, Y. and Sheng, C. and Lu, Y.-H. and Gao, J. and Chang, Y.-J. and Pang, X.-L. and others},
  title   = {Quantum simulation of particle pair creation near the event horizon},
  journal = {Natl. Sci. Rev.},
  volume  = {7},
  pages   = {1476--1484},
  year    = {2020},
  doi     = {10.1093/nsr/nwaa111}
}

@Article{Shi2023,
author={Shi, Yun-Hao
and Yang, Run-Qiu
and Xiang, Zhongcheng
and Ge, Zi-Yong
and Li, Hao
and Wang, Yong-Yi
and Huang, Kaixuan
and Tian, Ye
and Song, Xiaohui
and Zheng, Dongning
and Xu, Kai
and Cai, Rong-Gen
and Fan, Heng},
title={Quantum simulation of Hawking radiation and curved spacetime with a superconducting on-chip black hole},
journal={Nature Communications},
year={2023},
month={Jun},
day={05},
volume={14},
number={1},
pages={3263},
issn={2041-1723},
doi={10.1038/s41467-023-39064-6},
url={https://doi.org/10.1038/s41467-023-39064-6}
}

@misc{Rhyno2026,
  author        = {Rhyno, B. and Lapierre, B. and Vishveshwara, S. and Najafi, K. and Chitra, R.},
  title         = {Observing quantum many-body dynamics in emergent curved spacetime using programmable quantum processors},
  year          = {2026},
  eprint        = {2602.15524},
  archivePrefix = {arXiv}
}

@inproceedings{Casimir1948,
  author    = {Casimir, H. B. G.},
  title     = {On the attraction between two perfectly conducting plates},
  booktitle = {Proc. Kon. Ned. Akad. Wet.},
  volume    = {51},
  pages     = {793},
  year      = {1948}
}

@article{Chan2001,
  author  = {Chan, H. B. and Aksyuk, V. A. and Kleiman, R. N. and Bishop, D. J. and Capasso, F.},
  title   = {Quantum mechanical actuation of microelectromechanical systems by the {Casimir} force},
  journal = {Science},
  volume  = {291},
  pages   = {1941},
  year    = {2001}
}

@article{Spreng2024,
  author  = {Spreng, B. and Shelden, C. and Gong, T. and Munday, J. N.},
  title   = {Casimir repulsion with biased semiconductors},
  journal = {Optica Quantum},
  volume  = {2},
  pages   = {266},
  year    = {2024}
}

@article{Munday2009,
  author  = {Munday, J. N. and Capasso, F. and Parsegian, V. A.},
  title   = {Measured long-range repulsive {Casimir}--{Lifshitz} forces},
  journal = {Nature},
  volume  = {457},
  pages   = {170},
  year    = {2009}
}

@article{DeWitt1975,
  author  = {DeWitt, B. S.},
  title   = {Quantum field theory in curved spacetime},
  journal = {Phys. Rep.},
  volume  = {19},
  pages   = {295},
  year    = {1975}
}

@article{BezerradeMello2017,
  author  = {Bezerra de Mello, E. R. and Saharian, A. A. and Setare, M. R.},
  title   = {Casimir effect for parallel plates in a {Friedmann-Robertson-Walker} universe},
  journal = {Phys. Rev. D},
  volume  = {95},
  pages   = {065024},
  year    = {2017}
}

@article{Muniz2018,
  author  = {Muniz, C. and Tahim, M. and Cunha, M. and Vieira, H.},
  title   = {On the global {Casimir} effect in the {Schwarzschild} spacetime},
  journal = {J. Cosmol. Astropart. Phys.},
  volume  = {2018},
  number  = {01},
  pages   = {006},
  year    = {2018}
}

@article{deJuan2012,
  author  = {de Juan, F. and Sturla, M. and Vozmediano, M. A. H.},
  title   = {Space Dependent {Fermi} Velocity in Strained Graphene},
  journal = {Phys. Rev. Lett.},
  volume  = {108},
  pages   = {227205},
  year    = {2012},
  doi     = {10.1103/PhysRevLett.108.227205},
  eprint  = {1201.2656}
}

% --- APPENDICES ---

\newpage
\appendix

\section{Boundary conditions and Casimir energy of massless Dirac fermions}
\label{app:AppendixCasFlatSpacetime}

In this appendix, we detail the calculation of the Casimir energy for massless Dirac fermions in flat (1+1)-dimensional spacetime of finite spatial length $L$. We discuss periodic boundary conditions, twisted boundary conditions, and open boundary conditions. 

\subsection{Periodic boundary conditions}

The single-particle spectrum of the massless Dirac
Hamiltonian~\eqref{eq:DiracHamiltonian} consists of two branches corresponding to right- and left-moving fermions,
\begin{equation}
    \varepsilon_k^\pm = \pm \hbar v_F k,
\end{equation}
where $v_F$ is the Fermi velocity. Periodic boundary conditions impose the quantization
\begin{equation}
\label{eq:QuantizedMomenta}
    k = \frac{2\pi}{L} m, \qquad m \in \mathbb{Z}.
\end{equation}
The ground state of the system is a filled Dirac sea, where all negative-energy states are occupied. The vacuum energy is formally given by
\begin{equation} \label{eq:E-vac}
    E_\text{vac} = \sum_{k\leq 0} \varepsilon_k^+ + \sum_{k\geq 0} \varepsilon_k^-=
     - 2 \sum_{k > 0} \hbar v_F k.
\end{equation}
where we used the symmetry of the spectrum. Substituting the quantized momenta \eqref{eq:QuantizedMomenta} in \eqref{eq:E-vac}, we obtain
\begin{equation}
\label{eq:VacZetaFunction}
    E_\text{vac} = - 2 \hbar v_F \sum_{m=1}^{\infty} \frac{2\pi}{L} m
    = - \frac{4\pi \hbar v_F}{L} \sum_{m=1}^{\infty} m.
\end{equation}
The sum in Eq.~\eqref{eq:VacZetaFunction} diverges and has to be regularized. One way to do so is by introducing an ultraviolet cutoff. The Casimir energy is then obtained by subtracting the bulk contribution of the infinite system. This procedure is discussed in Appendix \ref{app:IrrelevantOperators}. Here, we proceed differently and use zeta-function regularization, which allows us to extract the finite Casimir energy without explicitly subtracting the bulk contribution. To this end, we introduce the Riemann $\zeta$-function, defined for $\Re(s) > 1$ as 
\begin{equation}
    \zeta(s) = \sum_{m=1}^{\infty} m^{-s}. \label{eq:Riemann-function}
\end{equation}
Using the analytic continuation of the $\zeta$-function to $s=-1$, for which $\zeta(-1)=-1/12$ \cite{apostol2013introduction}, we directly obtain the Casimir energy
\begin{equation}
\label{eq:VacZetaFunction2}
    E_\text{Cas} = - \frac{4\pi \hbar v_F}{L} \zeta(-1)= \frac{\pi \hbar v_F}{3L},
\end{equation}
which scales as $1/L$ and is in agreement with Eq.~\eqref{eq:CasimirEnergyDiracFermionsPBC}.

\subsection{Twisted boundary conditions}
We now consider the case where the Dirac fields satisfy the so-called Twisted boundary conditions 
\begin{equation}
\label{eq:generalizedBC}
    \hat{\Psi}(x+L) = e^{-2i\pi \varphi} \hat{\Psi}(x), \quad \hat{\bar{\Psi}}(x+L) = e^{2i\pi \varphi} \hat{\bar{\Psi}}(x),
\end{equation}
where $\varphi\in[0,1)$, with $\varphi=0$ corresponding to periodic boundary conditions and $\varphi=1/2$  to antiperiodic boundary conditions. We discuss in Appendix \ref{app:DetailsHTBM} how such boundary conditions are imposed by the addition of an external Aharonov--Bohm flux in the context of lattice fermions.

The Dirac Hamiltonian \eqref{eq:DiracHamiltonian} is still diagonalized
by a Fourier expansion in modes compatible with the twisted boundary conditions,
\begin{equation}
    \hat{\Psi}(x) = \dfrac{1}{\sqrt{L}}\sum_k e^{ikx}\hat{\Psi}_k.
\end{equation}
The twisted boundary conditions \eqref{eq:generalizedBC} impose quantization of momenta $e^{ikL} = e^{-2i\pi\varphi}$, which yields
\begin{equation}
    k(\varphi) = \dfrac{2\pi}{L}(m-\varphi),
\end{equation}
with $m\in\mathbb{Z}$. The corresponding dispersion relation consists of two branches
\begin{equation}
    \varepsilon_k^\pm(\varphi) = \pm \hbar v_F k(\varphi).
\end{equation}
As in the case of periodic boundary conditions, the ground state of the system is obtained by filling all negative-energy states, and the vacuum energy is formally given by
\begin{equation}
    E_\text{vac}(\varphi) = \sum_{\substack{k \\ \varepsilon_k^+(\varphi)\leq 0}} \varepsilon_k^+(\varphi) + \sum_{\substack{k \\ \varepsilon_k^-(\varphi)\leq 0}}\varepsilon_k^-(\varphi).
\end{equation}
When $0< \varphi <1$, this yields 
\begin{equation}
    E_\text{vac}(\varphi) = -\dfrac{2\pi\hbar v_F}{L}\left[\sum_{m= 0}^\infty (m+\varphi) + \sum_{m = 0}^\infty (m+1-\varphi)\right].
\end{equation}
Both sums are divergent and can be regularized by introducing the Hurwitz zeta function, defined for $\Re(s) >1$ and $\varphi>0$ as
\begin{equation}
    \zeta(s,\varphi) = \sum_{m=0}^\infty (m+\varphi)^{-s}, \label{eq:HurwitzZetaFunction}
\end{equation}
which generalizes the Riemann zeta function \eqref{eq:Riemann-function}. Using the analytic continuation of the Hurwitz zeta function at $s = -1$ \cite{apostol2013introduction},we obtain the Casimir energy as the renormalized vacuum energy:
\begin{equation}
\label{eq:VacEnergyHurwitz}
    E_\text{Cas}(\varphi) = -\dfrac{2\pi\hbar v_F}{L}\left[\zeta(-1, \varphi) + \zeta(-1, 1-\varphi)\right],
\end{equation}
where 
\begin{equation}
\label{eq:RegularizedHurwitz}
    \zeta(-1, \varphi) = -\dfrac{1}{2}\left(\varphi^2-\varphi+\dfrac{1}{6}\right).
\end{equation}
Upon substitution of \eqref{eq:RegularizedHurwitz}
into \eqref{eq:VacEnergyHurwitz}, the Casimir energy
simplifies to
\begin{equation}
\label{eq:AppCasimirEnergyDiracFermionsGBC}
    E_{\text{Cas}}(\varphi) = \frac{2 \pi \hbar v_F}{L}\left[\varphi(\varphi-1)+\dfrac{1}{6}\right].
\end{equation}
Remarkably, the sign of the Casimir energy, and hence
the nature of the Casimir force, depends on the boundary
conditions, as parametrized by $\varphi$. In particular: 
\begin{itemize}
    \item For $\varphi=0$, the fermionic fields satisfy
    periodic boundary conditions, and the Casimir energy
    is positive,
    $E_{\mathrm{Cas}}(0)=\frac{\pi\hbar v_F}{3L}$,
    resulting in a repulsive Casimir force.

    \item For $\varphi=1/2$, the fermionic fields satisfy
    antiperiodic boundary conditions, and the Casimir energy
    is negative,
    $E_{\mathrm{Cas}}(1/2)=-\frac{\pi\hbar v_F}{6L}$,
    resulting in an attractive Casimir force.
\end{itemize}

\subsection{Open boundary conditions}

For open boundary conditions, right- and left-moving fermions are related by reflection at the boundaries and are thus no longer independent. Following Ref.~\cite{Eggert1992}, we impose the boundary conditions corresponding to an open lattice chain with an even number of sites at half filling,
\begin{equation}
    \hat\psi_R(0)=-\hat\psi_L(0), \qquad \hat\psi_R(L)=\hat\psi_L(L).
\end{equation}
These boundary conditions ensure that the fermionic current vanishes at both ends of the interval. The eigenmodes of the Dirac Hamiltonian take the form
\begin{equation}
    \Psi_m(x)= \begin{pmatrix}
    \psi_{L,m}(x)\\
    \psi_{R,m}(x)
    \end{pmatrix}
    =\frac1{\sqrt{L}}\begin{pmatrix}
    A e^{-ik_m x}\\
    B e^{ik_m x}
    \end{pmatrix},
\end{equation}
with the normalization condition $|A|^2+|B|^2=1$.  
The boundary condition at the left end implies $A=-B$,
whereas the boundary condition at the right end requires
$e^{ik_m L}=-e^{-ik_m L}$.
The allowed wave numbers are thus quantized as
$k_m=\frac{\pi}{L}\left(m+\frac12\right)$, $m\in\mathbb{Z}$,
leading to a sequence of energy levels $\varepsilon_m=\hbar v_F k_m$. Since the left- and right-moving components are related by the boundary conditions, there is only
one independent eigenmode for each $m$.
Filling all negative-energy states corresponding to $m\leq -1$  we obtain the formal vacuum energy 
\begin{equation}
E_{\mathrm{vac}}
=\sum_{m=-\infty}^{-1}\varepsilon_m
=-\frac{\pi\hbar v_F}{L}
\sum_{m=0}^{\infty}\left(m+\frac12\right).
\end{equation}
Using the Hurwitz zeta-function regularization introduced in Eq.~\eqref{eq:HurwitzZetaFunction}, we obtain the Casimir energy
\begin{equation}
E_{\mathrm{Cas}} =-\frac{\pi\hbar v_F}{L} \zeta\left(-1,\frac12\right) =-\frac{\pi\hbar v_F}{24L}.
\end{equation}
This result agrees with that obtained from general CFT arguments~\cite{Blote1986}.

\section{Detailed derivation of the lattice Casimir effect for the homogeneous tight-binding model}
\label{app:DetailsHTBM}

In this appendix, we provide details on the calculation of the ground-state and Casimir energies of the homogeneous one-dimensional tight-binding model. We first consider periodic boundary conditions and then extend our analysis to twisted boundary conditions. The latter demonstrates that the lattice Casimir energy remains well defined beyond the case of periodic boundaries.

\subsection{Periodic boundary conditions}

\subsubsection{Ground-state energy}
\label{app:AppGSEnergyHTBL}

We consider the homogeneous tight-binding model \eqref{eq:HomogeneousTB} at half filling with periodic boundary conditions. In reciprocal space, the Hamiltonian takes the form
\begin{equation}
    \hat{H}_0 = \sum_{k\in \mathrm{1BZ}} \varepsilon_k\hat{c}^\dagger_k\hat{c}_k,
\end{equation}
where $\varepsilon_k = -2J_0\cos(ka)$ is the single-particle dispersion relation and $\mathrm{1BZ} = [-\pi/a,\,\pi/a)$ is the first Brillouin zone. The ground-state energy is
\begin{equation}
    E_\text{0} = \bra{\Omega_0}\hat{H}_0\ket{\Omega_0},
\end{equation}
with $\ket{\Omega_0}$ the ground state defined in Eq.~\eqref{eq:HomogeneousGS}. For $N\in 4\mathbb{N}$, the single-particle states
at $k=\pm k_F$ have zero energy. At half filling,
exactly one of these two states is occupied, leading
to a twofold degeneracy of the ground state.
Since neither state contributes to the ground-state
energy, both can be included in the following sum,
\begin{equation}
\begin{aligned}
    E_\text{0} &= -2J_0\sum_{k = -k_F}^{k_F}\cos(ka) \\[6pt]
    &= -2J_0\underbrace{\sum_{m = -N/4}^{N/4}\cos\left(\frac{2\pi m}{N}\right)}_{\displaystyle\equiv S},
\end{aligned}
\end{equation}
where we have set $k = 2\pi m / (Na)$ and assumed $N\in 4\mathbb{N}$ so that $m$ is an integer. To evaluate $S$, we identify it as the real part of a geometric series,
\begin{equation}
    S = \Re\left[\sum_{m = -N/4}^{N/4} e^{2i\pi m/N}\right].
\end{equation}
The sum inside the brackets is a so-called Dirichlet kernel, and evaluates to
\begin{equation}
    S = \frac{\sin\left(\dfrac{2\pi}{N}\left[\dfrac{N}{4}+\dfrac{1}{2}\right]\right)}{\sin\left(\dfrac{\pi}{N}\right)}.
\end{equation}
Using the identity $\sin(x + \pi/2) = \cos(x)$ in the numerator leads to the exact expression of the ground-state energy
\begin{equation}
\label{eq:AppGSEnergyPBC}
    E_\text{0} = -2J_0\cot\!\left(\frac{\pi}{N}\right).
\end{equation}
In the large-$N$ limit, using the expansion $\cot(x) = x^{-1} - x/3-x^3/45 + \mathcal{O}(x^5)$ around $x = 0$, we obtain
\begin{equation}
    E_\text{0} = -\frac{2J_0 N}{\pi} + \frac{2\pi J_0}{3N} +\frac{2\pi^3 J_0}{45N^3} + \mathcal{O}(N^{-5}).
\end{equation}
As explained in the main text, the 
leading finite-size correction defines the lattice Casimir energy
\begin{equation}
    E_\text{Cas} =  \frac{2\pi J_0}{3N} = \dfrac{\pi\hbar v_F}{3L},
\end{equation}
where $v_F = 2J_0a/\hbar$.

\subsubsection{Irrelevant operators and lattice corrections to the ground state energy}
\label{app:IrrelevantOperators}
The subleading finite-size corrections to the
ground-state energy can be attributed to irrelevant
operators of the low-energy theory.
This interpretation extends naturally to interacting
systems.
For the homogeneous tight-binding model, the single-particle dispersion is
\begin{equation}
    \varepsilon(k)=-2J_0\cos(ka).
\end{equation}
At half filling, expanding around a Fermi point, $k=k_F+q$ with $k_Fa=\pi/2$, gives
\begin{equation}
    \varepsilon(k_F+q) =     \hbar v_F \left[ q     -\frac{a^2}{6}q^3     +\frac{a^4}{120}q^5     +\mathcal O(a^6q^7)\right],
    \label{eq:DispersionIrrelevant}
\end{equation}
where $\hbar v_F=2J_0a$ and particle-hole symmetry implies that the expansion contains only odd powers of $q$.

The linear term defines the massless Dirac
fixed-point theory, while the nonlinear terms
generate higher-derivative corrections to the
effective Hamiltonian,
\begin{equation}
H_{\mathrm{eff}}=H_{\mathrm{Dirac}}
+\hbar v_F\sum_{p=2}^{\infty}
\tilde g_{2p}a^{2p-2}
\int dx\,\mathcal O_{2p}(x),
\end{equation}
where $\tilde g_4=-1/6$, $\tilde g_6=1/120$,
and
\begin{equation}
\mathcal O_{2p}(x)=
\hat{\bar\Psi}(x)\gamma^1
(-i\partial_x)^{2p-1}\hat\Psi(x).
\end{equation}
Since the fermionic fields at the massless Dirac
fixed point have scaling dimension $1/2$, the
operators $\mathcal O_{2p}$ have scaling dimensions
$\Delta_{2p}=2p$ and are therefore irrelevant
for $p\geq2$ in $(1+1)$ dimensions.

More generally, the low-energy effective Hamiltonian
of a one-dimensional critical system with dynamical
exponent $z=1$ can be written as
\begin{equation}
H_{\mathrm{eff}}=H_*+
\hbar v\sum_i\tilde g_i a^{\Delta_i-2}
\int dx\,\mathcal O_i(x),
\end{equation}
where $H_*$ is the fixed-point Hamiltonian,
$v$ is the velocity of low-energy excitations,
and $\tilde g_i$ are dimensionless couplings
associated with irrelevant operators $\mathcal O_i$
of scaling dimensions $\Delta_i>2$.

The finite-size contribution to the ground-state
expectation value of $\mathcal O_i$ scales as
$L^{-\Delta_i}$. Integrating over the system
length $L$ thus yields the first-order energy
correction
\begin{equation}
\delta E_i(L,a)\sim
\frac{\hbar v}{L}C_i\tilde g_i
\left(\frac{a}{L}\right)^{\Delta_i-2},
\end{equation}
where $C_i$ are dimensionless coefficients.
For the free-fermion model considered above,
the leading irrelevant operator $\mathcal O_4$
has scaling dimension $\Delta_4=4$, yielding
a correction of order $a^2/L^3$, in agreement
with the exact lattice result,
\begin{equation}
E_{0}(L,a) - E_\text{b}=E_{\mathrm{Cas}}(L)
+\frac{\pi^3\hbar v_Fa^2}{45L^3}
+\mathcal O\left(\frac{\hbar v_Fa^4}{L^5}\right). \label{eq:EfsIrrelevant}
\end{equation}
While the correction-to-scaling exponents are
determined by the continuum fixed point, the
corresponding amplitudes generally depend on
the microscopic couplings $\tilde g_i$.
In interacting systems, such as Luttinger liquids,
the scaling dimensions of irrelevant operators
may vary continuously with the interaction strength,
giving rise to noninteger powers of $a/L$.
Marginally irrelevant operators may additionally
generate logarithmic corrections.

The extensive bulk contribution has a different field-theoretical origin. For the noninteracting lattice model,
\begin{equation}
    E_{\rm b}     =     -\frac{2J_0N}{\pi}     =     -\frac{\hbar v_F}{\pi}\frac{L}{a^2}.
    \label{eq:BulkUVDivergence}
\end{equation}
At fixed $L$ and $v_F$, this contribution diverges
as $a^{-2}$ in the continuum limit, reflecting
the ultraviolet divergence of the Dirac sea.
Indeed, introducing a momentum cutoff
$\Lambda\sim a^{-1}$, we obtain
\begin{equation}
E_b^{\mathrm{Dirac}}
=-L\int_{-\Lambda}^{\Lambda}
\frac{dk}{2\pi}\hbar v_F|k|
=-\frac{\hbar v_F L\Lambda^2}{2\pi}.
\end{equation}
This cutoff-dependent contribution shifts the
ground-state energy without affecting the
excitation spectrum.

The ground-state energy can thus be decomposed as
\begin{equation}
E_0(L,a)=E_b(L,a)+E_{\mathrm{Cas}}(L)
+\sum_i\delta E_i(L,a),
\end{equation}
where $E_b$ is the bulk  UV-sensitive contribution,
$E_{\mathrm{Cas}}$ is the universal contribution
governed by the continuum fixed point, and
$\delta E_i$ are corrections generated by
irrelevant operators.
Since these corrections vanish in the continuum
limit, the Casimir energy can be defined as
\begin{equation}
E_{\mathrm{Cas}}(L)=
\lim_{a\to0}\left[E_0(L,a)-E_b(L,a)\right],
\end{equation}
where the limit is taken at fixed physical length,
low-energy parameters, and boundary conditions
of the effective continuum fields.

\subsubsection{Boundary conditions for the low-energy fields and oscillations of the lattice Casimir energy}

We now discuss an apparent issue in the definition of the lattice Casimir energy. Recently, a similar lattice model of fermions was studied, and it was observed that the Casimir energy oscillates as a function of the number of lattice sites \cite{Ishikawa2020}. This implies that one cannot define unambiguously the Casimir energy in the limit of zero lattice spacing $a\to 0$. This apparent issue was studied in a later work \cite{Mandlecha2022}, where it was argued that, by using suitable extrapolation techniques, a Casimir energy could be unambiguously defined in the continuum limit.

Here, we provide an alternative interpretation of these
oscillations in terms of the boundary conditions of the
low-energy fields. In our model, the position of the Fermi points relative to the discrete set of allowed lattice momenta depends on $N\text{ mod } 4$. As shown in  eq. \eqref{eq:LowEnergyFieldsBC}, this dependence is encoded in the boundary conditions of the low-energy fields, see eq. \eqref{eq:LowEnergyFieldsBC}.

To illustrate this mechanism, let us consider the case of an even number of lattice sites. The low-energy fields satisfy periodic boundary conditions when $N = 4p$, and antiperiodic boundary conditions when $N = 4p+2$. Therefore, as the (even) number of lattice sites is varied, the lattice Casimir energy reads
\begin{equation}
    E_\text{Cas} = \begin{cases}
        \dfrac{\pi \hbar v_F}{3L} & \text{if } N = 4p,\\
        \vspace{-0.2cm}\\
        -\dfrac{\pi \hbar v_F}{6L} & \text{if } N = 4p+2.
    \end{cases}
\end{equation}
The cases where $N = 4p+1$ and $N = 4p+3$ can be treated in a similar manner. Each of the four sectors labeled by $N\bmod 4$ corresponds to a specific set of boundary conditions for the low-energy fields. Within each sector, the lattice Casimir energy therefore exhibits a smooth dependence on system size and admits a well-defined continuum limit.

\subsection{Twisted boundary conditions}

We now study the lattice Casimir effect when the lattice fermionic operators satisfy twisted boundary conditions 
\begin{equation}
    \hat{c}_{N+1} = e^{-2\pi i \varphi} \hat{c}_1, \quad \hat{c}^\dagger_{N+1} = e^{2\pi i \varphi} \hat{c}^\dagger_1.
\end{equation}
We first show that such boundary conditions are realized whenever an Aharonov--Bohm flux is applied, and then discuss the lattice Casimir effect in such a setup. 

\subsubsection{Twisted boundary conditions as an Aharonov--Bohm flux}

We consider a minimal model of free spinless fermions of charge $q$, hopping on a one-dimensional lattice with nearest-neighbor tunneling. The system is subjected to periodic boundary conditions, so that the lattice forms a ring of length $L = Na$, where $N$ is the number of sites and $a$ the lattice spacing. We further thread the ring with an Aharonov--Bohm flux $\Phi$. The dynamics of the system is governed by the Hamiltonian 
\begin{equation}
\label{eq:AppHomogeneousTBFlux}
    \hat{H}_0(\Phi) = -J_0 \sum_{j=1}^{N} \left( e^{-i\Phi_{j, j+1}}\hat{c}^\dagger_j \hat{c}_{j+1} + e^{i\Phi_{j, j+1}}\hat{c}^\dagger_{j+1} \hat{c}_j \right),
\end{equation}
where $J_0>0$ is the hopping amplitude, $\hat{c}_j$ ($\hat{c}^\dagger_j$) annihilates (creates) a fermion on site $j$, and $\Phi_{j, j+1}$ is a real Peierls phase accounting for the flux threading the ring \cite{hofstadter1976}. The fermionic operators satisfy the canonical anticommutation relations
\begin{equation}
    \{\hat{c}_j, \hat{c}^\dagger_{j'}\} = \delta_{jj'}, \quad 
    \{\hat{c}_{j}, \hat{c}_{j'}\} = \{\hat{c}^\dagger_{j}, \hat{c}^\dagger_{j'}\} = 0,
\end{equation}
together with periodic boundary conditions $\hat{c}_{N+1}^{(\dagger)} = \hat{c}_1^{(\dagger)}$. 
The form of the Peierls phase depends on the gauge choice. There are two natural choices: the flux can be distributed uniformly over the whole lattice $\Phi_{j, j+1} = (2\pi/N) \Phi/\Phi_0$, or it can be localized on the link between the $N$-th and first lattice sites, $\Phi_{j, j+1} = 2\pi \Phi/\Phi_0\delta_{j, N}$. Here, $\Phi_0 = h/|q|$ is the flux quantum and, to lighten notation, we introduce the dimensionless parameter $\varphi = \Phi/\Phi_0$. Without loss of generality, we focus the discussion on $0\leq \varphi \leq 1$.

Localizing the flux to a single link is particularly convenient as it allows us to rewrite the original Hamiltonian \eqref{eq:AppHomogeneousTBFlux} as a standard tight-binding Hamiltonian without flux
\begin{equation}
\label{eq:AppHomogeneousTB}
    \hat{H}_0 = -J_0 \sum_{j=1}^{N} \left(\hat{c}^\dagger_j \hat{c}_{j+1} + \hat{c}^\dagger_{j+1} \hat{c}_j \right),
\end{equation}
with fermionic operators satisfying twisted boundary conditions
\begin{equation}
\label{eq:AppTwistedBoundaryConditions}
    \hat{c}_{N+1} = e^{-2\pi i \varphi} \hat{c}_1, \quad \hat{c}^\dagger_{N+1} = e^{2\pi i \varphi} \hat{c}^\dagger_1.
\end{equation}
This shows that the homogeneous tight-binding model with twisted boundary conditions is equivalent to the homogeneous tight-binding model on a circle threaded by an Aharonov--Bohm flux.

\subsubsection{Ground-state energy and lattice Casimir effect}

Since the Hamiltonian \eqref{eq:AppHomogeneousTB} is invariant under lattice translations, it is diagonalized using a discrete Fourier transform $\hat{c}_j = N^{-1/2} \sum_{k} e^{ikja} \hat{c}_k$, where the momentum $k$ is constrained by the twisted boundary conditions \eqref{eq:AppTwistedBoundaryConditions}
\begin{equation*}
    k(\varphi) = \frac{2\pi}{L}\left(m-\varphi\right),
\end{equation*}
and $m$ is an integer, which can take $N$ different values. The allowed values for $m$ depend on the number of lattice sites. In this basis, the Hamiltonian reads
\begin{equation}
    \hat{H}_0 = \sum_{k \in \text{1BZ}} \varepsilon_k(\varphi)\hat{c}^\dagger_k \hat{c}_k,
\end{equation}
where the dispersion relation is given by $\varepsilon_k(\varphi) = -2 J_0 \cos(k(\varphi)a)$. The many-body ground state of the system $\ket{\Omega_0}$ is defined as the fermionic state with all negative energy single-particle states occupied
\begin{equation}
\label{eq:AppHomogeneousGSPhi}
    \ket{\Omega_0(\varphi)} = \prod_{\substack{k(\varphi) \\ \varepsilon_k(\varphi)\leq 0}} \hat{c}^\dagger_{k} \ket{0},
\end{equation}
where $\ket{0}$ is the vacuum state.

The ground-state energy is given by
\begin{equation}
    E_0(\varphi) = \bra{\Omega_0(\varphi)}\hat{H}_0\ket{\Omega_0(\varphi)}.
\end{equation}
To lighten the discussion, we focus on the case where $N\in 4\mathbb{N}$, but everything we say here can be extended to any number of lattice sites. A similar calculation to what was done in Appendix \ref{app:AppGSEnergyHTBL} yields, for $0\leq \varphi \leq 1$,
\begin{equation}
\label{eq:AppGSEnergyGBC}
    E_0(\varphi) = -2J_0 \dfrac{\cos\left(\dfrac{2\pi}{N}(\varphi-1/2)\right)}{\sin\left(\dfrac{\pi}{N}\right)}.
\end{equation}
We recover \eqref{eq:AppGSEnergyPBC} when $\varphi = 0$ and $\varphi = 1$.

In the large $N$ limit, the ground-state energy \eqref{eq:AppGSEnergyGBC} can be expanded as 
\begin{equation}
    E_0(\varphi) = -\dfrac{2J_0 N}{\pi} +\dfrac{4\pi J_0 a}{L}\left[\varphi(\varphi-1)+\dfrac{1}{6}\right] + \mathcal{O}\left(N^{-3}\right).
\end{equation}
We readily identify the lattice Casimir energy, written in terms of the Fermi velocity $v_F = 2J_0 a /\hbar$ and $L = Na$
\begin{equation}
    E_{\text{Cas}}(\varphi) = \frac{2 \pi \hbar v_F}{L}\left[\varphi(\varphi-1)+\dfrac{1}{6}\right].
\end{equation}
This expression coincides with the Casimir energy of massless Dirac fermions in a flat (1+1)-dimensional spacetime \eqref{eq:AppCasimirEnergyDiracFermionsGBC}. By tuning the value of $\varphi$ (or equivalently, the Aharonov--Bohm flux), the sign of the lattice Casimir energy can be continuously changed, going from repulsive ($\varphi = 0$) to attractive ($\varphi = 1/2$). 

\section{Dirac fermions in curved spacetime}
\label{app:DiracFermionsCurvedSpacetime}

In this appendix, we review how to couple Dirac fermions to a curved spacetime. We momentarily work in units where $\hbar = v_F = 1$. Greek indices $\mu, \nu,\cdots$ denote the coordinate basis indices, and Latin indices $a, b, \cdots$ denote the tangent frame indices.

\subsection{Levi-Civita connection, vielbeins and spin connection}

\subsubsection{Levi-Civita connection and curvature tensor}

We denote by $g$ the curved spacetime metric, and $\eta_{ab} = \text{diag}(1, -1)$ the flat spacetime metric. The Levi-Civita connection associated with the metric $g$ is denoted $\Gamma$, and has components, in the coordinate basis \cite{nakahara2018geometry},
\begin{equation}
\label{eq:Levi-Civita_connection}
    \Gamma^{\mu}_{\nu\lambda} = \dfrac{1}{2}g^{\mu\rho}(\partial_\nu g_{\rho\lambda} + \partial_\lambda g_{\rho\nu} - \partial_\rho g_{\nu\lambda}).
\end{equation}
It is torsion-free, and is therefore symmetric in its lower indices $\Gamma^{\mu}_{\nu\lambda} = \Gamma^{\mu}_{\lambda\nu}$. The covariant derivative of a tensor field associated with the Levi-Civita connection is denoted $\nabla$. For example, the covariant derivative of a vector field $V$ has components 
\begin{equation}
    \nabla_\mu V^\nu = \partial_\mu V^\nu + \Gamma^{\nu}_{\mu\lambda} V^\lambda.
\end{equation}
More generally, the covariant derivative of a tensor of type $(p, q)$ is given by 
\begin{equation}
\label{eq:CovariantDerivativeTensor}
    \begin{aligned}
        \nabla_\lambda T^{\mu_1\cdots \mu_p}{}_{\nu_1\cdots \nu_q} &= \partial_\lambda T^{\mu_1\cdots \mu_p}{}_{\nu_1\cdots \nu_q}\\
        &+\sum_{i = 1}^p \Gamma^{\mu_i}_{\lambda\rho}T^{\mu_1\cdots \rho\cdots \mu_p}{}_{\nu_1\cdots \nu_q}\\
        & - \sum_{j = 1}^q \Gamma^{\rho}_{\lambda\nu_j}T^{\mu_1\cdots \mu_p}{}_{\nu_1\cdots \rho\cdots \nu_q}
    \end{aligned}
\end{equation}
The invariant volume element is $\sqrt{-g}\dd ^2 x$, where $g = \det(g_{\mu\nu})$ is the determinant of the metric coefficients in a coordinate system. 

The spacetime curvature is characterized by the Riemann curvature tensor whose components are
\begin{equation}
\label{eq:RiemannCurvatureTensor}
    R^\kappa{}_{\lambda\mu\nu} = \partial_\mu\Gamma^\kappa_{\nu\lambda}- \partial_\nu \Gamma^\kappa_{\mu\lambda}+\Gamma^\eta_{\nu\lambda}\Gamma^\kappa_{\mu\eta}- \Gamma^\eta_{\mu\lambda}\Gamma^\kappa_{\nu\eta}.
\end{equation}
The Ricci scalar is subsequently defined as \begin{equation}
    \mathcal{R}  = g^{\mu\nu}R^\lambda{}_{\mu\lambda\nu}.
\end{equation}

\subsubsection{Vielbeins and spin connection}

At each spacetime point $x$, the metric may be diagonalized by a set of vielbeins $\{e^a_{\ \mu}(x)\}$ which are defined by
\begin{equation}
    g_{\mu\nu}(x) = e^a{ }_\mu(x) e^b{}_{\nu}(x)\eta_{ab}.
\end{equation}
The inverse vielbeins are denoted $E_a{}^\mu(x)$ and are defined by the equations
\begin{equation}
    e^a{}_\mu(x) E_a{}^{\nu}(x) = \delta_{\mu}^\nu \quad \text{and} \quad e^a{}_\mu(x) E_b{}^\mu(x) = \delta^a_b.
\end{equation}
The set of vielbeins defines the so-called tangent frame. Given a vector field $V$ with components $V^\mu$ in coordinate basis, we express its components in the tangent frame as 
\begin{equation}
    V^a(x) := e^a{}_\mu(x)  V^\mu(x).
\end{equation}
Importantly, we raise and lower coordinate basis indices with the curved spacetime metric $g$, and we raise and lower tangent frame basis indices with the flat spacetime metric $\eta$.\\

Given a Levi-Civita connection, and a set of vielbeins, we define the spin connection $\omega$ whose components are 
\begin{equation}
\label{eq:spin_connection_components}
    \omega_{\mu}{}^a{}_b(x) := e^a{}_\nu(x) \nabla_\mu E_b{}^{\nu}(x).
\end{equation}
Here the Levi-Civita covariant derivative acts only on the coordinate basis index of the inverse vielbein. Importantly, the spin connection components are antisymmetric in the tangent frame indices
\begin{equation}
\label{eq:antisymmetry_connection_components}
    \omega_{\mu ab}(x) = -\omega_{\mu ba}(x).
\end{equation} 

\subsection{Dirac fermions in flat spacetime}
In flat spacetime relativistic field theory, classical spin-$\frac{1}{2}$ fermions are described by spinor fields $\Psi(x)$. The classical action governing their dynamics is constructed using a set of matrices $\{\gamma^a\}$ which satisfy the Clifford algebra
\begin{equation}
    \{\gamma^a, \gamma^b\} = 2\eta^{ab}.
\end{equation}
In two spacetime dimensions, a spinor field has two components, and the Clifford algebra is generated by two $2\times 2$ matrices. For our purposes, it is convenient to choose the following representation of the Clifford algebra
\begin{equation}
    \gamma^0 = \sigma_x \quad \text{and} \quad \gamma^1 = i\sigma_y,
\end{equation}
where $\sigma_x, \sigma_y$ and $\sigma_z$ are the Pauli matrices. The dynamics of massless spin-$\frac{1}{2}$  fermions in flat spacetime is governed by the so-called Dirac action. In its symmetric form, it is written as 
\begin{equation}
\label{eq:FlatSTDiracAction}
    S = \dfrac{i}{2}\int \dd^2 x \ \bar{\Psi} \gamma^a\overset{\leftrightarrow}{\partial_a}\Psi,
\end{equation}
where $\bar{\Psi} = \Psi^\dagger \gamma^0$ is the so-called Dirac adjoint, and the symmetric derivative is
\begin{equation}
    \bar{\Psi} \gamma^a\overset{\leftrightarrow}{\partial_a}\Psi = \bar{\Psi} \gamma^a\partial_a\Psi - (\partial_a \bar{\Psi})\gamma^a \Psi.
\end{equation}

\subsection{Fermions in curved spacetime}
To couple spin-$\frac{1}{2}$ fermions to curved spacetime, it is convenient to introduce the local gamma matrices $\underline{\gamma}^\mu(x)$, which are obtained from flat spacetime gamma matrices $\gamma^a$ as
\begin{equation}
    \underline{\gamma}^\mu(x) := E_a{}^\mu(x)\gamma^a.
\end{equation}
These curved spacetime Dirac matrices satisfy the modified Clifford algebra
\begin{equation}
    \{\underline{\gamma}^\mu(x), \underline{\gamma}^\nu(x)\} = 2g^{\mu\nu}(x).
\end{equation}
The coupling of spinors to curved spacetime requires the introduction of the spinor covariant derivative $D_\mu$, defined as
\begin{equation}
    D_\mu\Psi = \partial_\mu \Psi + \frac{1}{4}\omega_{\mu ab}\gamma^{ab}\Psi,
\end{equation}
where $\gamma^{ab} = \frac{1}{2}[\gamma^a,\gamma^b]$. The covariant derivative of the Dirac adjoint is defined as
\begin{equation}
    D_\mu \bar{\Psi} = \partial_\mu \bar{\Psi}  - \frac{1}{4}\omega_{\mu ab}\bar{\Psi}\gamma^{ab}.
\end{equation}
The minimal coupling of Dirac fermions to a background curved spacetime is achieved by \cite{Parker_Toms_2009}
\begin{enumerate}[label=(\roman*)]
    \item replacing the integration measure $\dd^2 x$ by the invariant volume element $\dd^2x \sqrt{-g}$,
    \item replacing the flat spacetime gamma matrices $\gamma^a$ by their curved spacetime counterparts $\underline{\gamma}^\mu$,
    \item replacing the partial derivative $\partial_a$ by the spinor covariant derivative $D_\mu$.
\end{enumerate}
Applying the minimal coupling procedure to the flat spacetime Dirac action \eqref{eq:FlatSTDiracAction} yields
\begin{equation}
    S = \dfrac{i}{2}\int \dd^2 x \sqrt{-g} \ \bar{\Psi} \underline{\gamma}^\mu\overset{\leftrightarrow}{D_\mu}\Psi,
\end{equation}
and the symmetric covariant derivative is 
\begin{equation}
    \bar{\Psi} \underline{\gamma}^\mu\overset{\leftrightarrow}{D_\mu}\Psi = \bar{\Psi} \underline{\gamma}^\mu D_\mu\Psi-(D_\mu\bar{\Psi}) \underline{\gamma}^\mu \Psi
\end{equation}
Importantly, the curved spacetime Dirac action is invariant under coordinate transformations, local Lorentz transformations and Weyl transformations \cite{bertlmann2000anomalies}. Furthermore, it reduces to the usual flat-space Dirac action when $g_{\mu\nu} = \eta_{\mu\nu}$. Finally, we note that, in $(1+1)$-dimensional spacetime 
\begin{equation}
\label{eq:2DCurvedSTDiracAction}
    S = \dfrac{i}{2}\int \dd^2 x \sqrt{-g} \ \bar{\Psi} \underline{\gamma}^\mu\overset{\leftrightarrow}{\partial_\mu}\Psi\equiv \int \dd^2 x \ \mathcal{L}.
\end{equation}

\subsection{Curved spacetime Dirac Hamiltonian}

The conjugate momenta to the fields $\Psi(x)$ and $\bar{\Psi}(x)$ are
\begin{equation}
\begin{aligned}
    \Pi^\Psi &= \pdv{ \mathcal{L}}{(\partial_0\Psi)} = \dfrac{i}{2}\sqrt{-g}\bar{\Psi}\underline{\gamma}^0,\\
    \Pi^{\bar{\Psi}} &= \pdv{ \mathcal{L}}{(\partial_0\bar{\Psi})} = -\dfrac{i}{2}\sqrt{-g}\underline{\gamma}^0\Psi.
\end{aligned}
\end{equation}
The Hamiltonian density $\mathcal{H}$ is obtained from the Lagrangian density $\mathcal{L}$ via the usual Legendre transform. In $(1+1)$-dimensional spacetime, this yields the following Dirac Hamiltonian in curved spacetime
\begin{equation}
\label{eq:AppCurvedSpacetimeDiracH}
    H = -\frac{i}{2}\int \dd x \sqrt{-g} \ \bar{\Psi}\underline{\gamma}^1(x)\overset{\leftrightarrow}{\partial_x}\Psi.
\end{equation}

\subsection{Metric with a position-dependent Fermi velocity}

We now consider the specific metric
\begin{equation}
\label{eq:AppITBMMetric}
    \dd s^2 = f(x)^2 v_F^2\dd t^2 - \dd x^2,
\end{equation}
where we have restored the Fermi velocity $v_F$, and $f$ is a strictly positive function. The metric tensor is diagonal and given by, in the $(v_Ft, x)$ coordinates, 
\begin{equation}
    g_{\mu\nu}(x) = \begin{pmatrix}
        f(x)^2 & 0\\
        0 & -1
    \end{pmatrix},
\end{equation}
and the vielbein may be chosen as $e^{0}{}_0(x) = f(x)$, $e^{1}{}_1(x) = 1$, and off-diagonal elements taken to be zero. Notice that there is a freedom in the choice of vielbein. For example, taking $e^{1}{}_1(x) = \pm 1$ does not change the resulting metric. However, we must impose that observables of the low-energy theory and the underlying lattice model coincide, which is achieved if $e^{1}{}_1(x) = 1$. The inverse vielbeins are $E_0{}^{0}(x) = 1/f(x)$, $E_1{}^1(x) = 1$, and off-diagonal elements are zero.

To obtain an explicit form of the curved spacetime Dirac Hamiltonian \eqref{eq:AppCurvedSpacetimeDiracH}, we compute the curved spacetime gamma matrices
\begin{equation}
    \underline{\gamma}^0(x) = \frac{1}{f(x)}\gamma^0, \quad \underline{\gamma}^1(x) = \gamma^1.
\end{equation}
Plugging these into the expression for the curved spacetime Dirac Hamiltonian \eqref{eq:AppCurvedSpacetimeDiracH} and restoring the constants yields 
\begin{equation}
\label{eq:DiracHamiltonianCurvedSTITBM}
    H = \frac{i\hbar}{2}\int \dd x \ v_F(x)  \Psi^\dagger\sigma_z\overset{\leftrightarrow}{\partial_x}\Psi,
\end{equation}
where 
\begin{equation}
    v_F(x)  \Psi^\dagger\sigma_z\overset{\leftrightarrow}{\partial_x}\Psi = v_F(x)\Psi^\dagger\sigma_z\partial_x\Psi - v_F(x)(\partial_x\Psi^\dagger)\sigma_z\Psi,
\end{equation}
and $v_F(x) = f(x)v_F$ is a local Fermi velocity. 

Finally, the quantum version of the classical Hamiltonian \eqref{eq:DiracHamiltonianCurvedSTITBM} is obtained upon canonical quantization of the classical fields. For the metric \eqref{eq:AppITBMMetric}, canonical quantization yields the same anticommutation relations as in flat spacetime \cite{Parker_Toms_2009}
\begin{equation}
\label{eq:AppCanonicalAnticommRel}
    \{\hat{\Psi}_\alpha(x,t), \hat{\Psi}^\dagger_\beta(y,t)\} = \delta_{\alpha\beta}\delta(x-y),
\end{equation}
and all other anticommutation relations vanish. Here, $\delta(x-y)$ is the flat-spacetime delta-function satisfying $\int \delta(x-y) f(x) \dd x = f(y)$. Therefore, the quantized curved spacetime Dirac Hamiltonian is 
\begin{equation}
\label{eq:AppCurvedSTDiracHamiltonianITBMmetric}
    \hat{H} = \frac{i\hbar }{2}\int \dd x \ v_F(x)  \hat{\Psi}^\dagger(x)\sigma_z\overset{\leftrightarrow}{\partial_x}\hat{\Psi}.
\end{equation}
Together with the canonical anticommutation relations \eqref{eq:AppCanonicalAnticommRel}, this reproduces the quantum theory obtained from the flat spacetime Dirac Hamiltonian \eqref{eq:DiracHamiltonian} by promoting the constant Fermi velocity to a position-dependent one, $v_F\to v_F(x)$, as claimed in Section~\ref{Sec:EmergenceCurvedST}.

\section{Computation of the energy-momentum tensor from Ward identities}
\label{App:AnomalousWardIdentities}

In this appendix, we compute the Casimir energy starting from the Ward identities \eqref{eq:AnomalousWardIdentities} for the metric \eqref{eq:ITBMMetric} on a spatial domain of length $L$.

\subsection{Connection coefficients and Ricci scalar}
We first compute the connection coefficients and the Ricci scalar associated with the metric \eqref{eq:ITBMMetric}, which enter the Ward identities \eqref{eq:AnomalousWardIdentities}.

Using the definition of the Levi-Civita connection \eqref{eq:Levi-Civita_connection}, we find that the only non-vanishing Christoffel symbols are
\begin{equation}
\label{eq:ConnectionCoefficientsITBM}
    \Gamma^{0}_{10} = \Gamma^{0}_{01} = \dfrac{f'(x)}{f(x)} \quad \text{and} \quad \Gamma^{1}_{00} = f(x)f'(x),
\end{equation}
where primes denote derivatives with respect to the spatial coordinate $x$.

Due to the diagonal form of the metric, and the antisymmetry of the Riemann tensor, the Ricci scalar reduces to
\begin{equation}
     \mathcal{R}= g^{00}R^1{}_{010}+ g^{11}R^{0}{}_{10 1},
\end{equation}
where the components of the Riemann curvature tensor are given in \eqref{eq:RiemannCurvatureTensor}. Substituting the connection coefficients \eqref{eq:ConnectionCoefficientsITBM} into the definition of the Riemann tensor yields
\begin{equation}
    R^{1}{}_{010} = f(x)f''(x) \quad \text{and} \quad R^0{}_{101} = -\dfrac{f''(x)}{f(x)}.
\end{equation}
The curvature scalar is therefore
\begin{equation}
\label{eq:CurvatureScalarITBMMetric}
    \mathcal{R}(x) = 2\dfrac{f''(x)}{f(x)}.
\end{equation}

\subsection{Solution to the Ward identities}

We now determine the vacuum expectation value of the energy-momentum tensor from the Ward identities \eqref{eq:AnomalousWardIdentities}. In what follows, we assume that both the metric and the vacuum expectation value of the energy-momentum tensor are stationary. We furthermore use the shorthand notation $T^\mu{}_\nu \equiv \langle\hat{T}^\mu{}_\nu\rangle$.

Using the connection coefficients \eqref{eq:Levi-Civita_connection},  and the covariant derivative of a tensor of type $(1,1)$ \eqref{eq:CovariantDerivativeTensor}, the Ward identities reduce to the following system of equations:
\begin{equation}
    \begin{aligned}
         \dfrac{\dd}{\dd x}\Big[f(x)^2 T^{1}{}_1\Big] &= \dfrac{\hbar v_F}{48\pi}\mathcal{R}\left.\dfrac{\dd f^2}{\dd x}\right|_x \\
        \dfrac{\dd}{\dd x}\Big[f(x) T^1{}_{0}\Big] &= 0 \\
        T^0{}_0+T^{1}{}_1 &= \dfrac{\hbar v_F}{24\pi}\mathcal{R}\\
        f(x)^2 T^{0}{}_1 &= -T^1{}_{0},
    \end{aligned}
\end{equation}
The general solution is 
\begin{equation}
\label{eq:SolutionWardIdentities}
    \begin{aligned}
        T^{1}{}_1 &=\dfrac{k_0}{f(x)^2} + \dfrac{\hbar v_F}{48\pi f(x)^2}\displaystyle\int^x \dd y \ \mathcal{R}(y)\left.\dfrac{\dd f^2}{\dd y}\right|_y \\   
        T^1{}_{0} &= \dfrac{k_1}{f(x)} \\
        T^0{}_0 &= -\dfrac{k_0}{f(x)^2}- \dfrac{\hbar v_F}{48\pi f(x)^2}\displaystyle\int^x \dd y \ \mathcal{R}(y)\left.\dfrac{\dd f^2}{\dd y}\right|_y +\dfrac{\hbar v_F}{24\pi}\mathcal{R}(x)
        \\
        T^{0}{}_1 &= -\dfrac{k_1}{f(x)^3}, 
    \end{aligned}
\end{equation}
where $k_0$ and $k_1$ are integration constants encoding information about the quantum theory and the boundary conditions. These coefficients cannot be determined from the Ward identities alone.

We are primarily interested in the component $T^0{}_0$ of the energy-momentum tensor. Time-translation invariance of the metric implies the existence of a Killing vector $\xi = (1,0)$. The corresponding conserved charge defines the vacuum energy
\begin{equation}
\label{eq:AppVacEnergyKilling}
    E_\text{vac} = \int_0^L \dd x \sqrt{-g} \ T^{0}{}_\nu \ \xi^\nu = \int_0^L \dd x \sqrt{-g} \ T^{0}{}_0,
\end{equation}
and the vacuum energy density is identified as
\begin{equation}
    \varepsilon(x) = \sqrt{-g} \ T^0{}_0 = f(x) T^0{}_0(x).
\end{equation}

For the metric \eqref{eq:ITBMMetric}, the Ricci scalar is given by \eqref{eq:CurvatureScalarITBMMetric}. Consequently, the integral appearing in the solution of the Ward identities \eqref{eq:SolutionWardIdentities} can be evaluated explicitly 
\begin{equation}
    \int^x \dd y \ \mathcal{R}(y) \frac{\dd f(y)^2}{\dd y} = 2f'(x)^2,
\end{equation}
where the additive constant has been absorbed in $k_0$.

Determining $k_0$ requires additional information
about the quantum state under consideration. More specifically, we fix $k_0$ by matching the vacuum energy \eqref{eq:AppVacEnergyKilling} to the vacuum energy of the quantum theory in flat spacetime obtained through a Weyl transformation. To this end, we introduce the spatial coordinate 
\begin{equation}
    s(x) = \int_0^x \dfrac{\dd x'}{f(x')}.
\end{equation}
In these coordinates, the metric is conformally equivalent to a flat metric on a spatial interval of effective length
\begin{equation}
    \tilde{L} = \int_0^L \dfrac{\dd x}{f(x)}.
\end{equation}
A Weyl transformation maps the (classical) curved spacetime Dirac Hamiltonian \eqref{eq:AppCurvedSTDiracHamiltonianITBMmetric} to its flat spacetime counterpart defined on a spatial interval of length $\tilde{L}$. The corresponding vacuum energy was derived in Appendix \ref{app:AppendixCasFlatSpacetime}, and is given by $E_\text{vac} = \frac{\pi \hbar v_F}{3\tilde{L}}$. A comparison with \eqref{eq:AppVacEnergyKilling} in the flat spacetime limit yields
\begin{equation}
    k_0 = -\dfrac{\pi \hbar v_F}{3\tilde{L}^2}.
\end{equation}

The vacuum energy density can thus be decomposed into three contributions $\varepsilon(x) = \varepsilon_1(x) + \varepsilon_2(x) + \varepsilon_3(x)$, where
\begin{equation}
    \begin{aligned}
        \varepsilon_1(x) &= \dfrac{\pi \hbar v_F}{3f(x)\tilde{L}^2}\\
        \varepsilon_2(x) &= - \dfrac{\hbar v_F}{48\pi f(x)}\displaystyle\int^x \dd y \ \mathcal{R}(y)\left.\dfrac{\dd f^2}{\dd y}\right|_y\\
        \varepsilon_3(x) &= \dfrac{\hbar v_F}{24\pi}\mathcal{R}(x)f(x).
    \end{aligned} \label{eq:e1e2e3}
\end{equation}
These contributions have distinct physical origins. The first term, $\varepsilon_1(x)$, is the only contribution that remains non-vanishing in the flat spacetime limit. It is therefore interpreted as the curved-spacetime generalization of the Casimir energy density. The second and third terms originate from the spacetime curvature, and more precisely, from the trace anomaly. 

Using the explicit expression for the Ricci scalar \eqref{eq:CurvatureScalarITBMMetric}, the curvature-induced contributions reduce to 
\begin{equation}
\label{eq:AppEnergyScales}
     \begin{aligned}
         \varepsilon_2(x) &= - \dfrac{\hbar v_F}{24\pi}\dfrac{f'(x)^2}{ f(x)}\\
        \varepsilon_3(x) &= \dfrac{\hbar v_F}{12\pi}f''(x).
     \end{aligned}
\end{equation}
Although both terms contribute to the local vacuum energy density, $\varepsilon_3$ is a total derivative, and therefore does not contribute to the integrated vacuum energy for a periodic profile. However, it affects the local energy distribution. This is detailed in Appendix \ref{app:EnergyDensity}.

Integrating the energy density over the spatial domain and introducing the local Fermi velocity $v_F(x) = f(x) v_F$, we finally obtain
\begin{equation}
\label{eq:AppVacuumEnergy}
    E_\text{vac} = \dfrac{\pi \hbar}{3\int_0^L \frac{\dd x}{v_F(x)}}- \dfrac{\hbar}{24\pi}\int_0^L \dd x \ \dfrac{v_F'(x)^2}{v_F(x)}.
\end{equation}
The first term in Eq. \eqref{eq:AppVacuumEnergy} results from the integration of $\varepsilon_1$, and the second term from the integration of the curvature-induced contribution $\varepsilon_2$. 

Finally, we note that, for a periodic system, $v_F$ is a function of $x/L$. We therefore perform the change of variables $x\to u = x/L$ to rewrite the vacuum energy as
\begin{equation}
\label{eq:VacuumEnergyDimensionlessIntegrals}
    E_\text{vac} = \dfrac{\pi \hbar}{3L\int_0^1 \frac{\dd u}{v_F(u)}}- \dfrac{\hbar}{24\pi L}\int_0^1 \dfrac{\dd u}{v_F(u)}\left(\dfrac{\dd v_F(u)}{\dd u}\right)^2.
\end{equation}
For a periodic function, $v_F(u)$ is $L$-independent. Therefore, all the system-size dependence is contained in the overall $L^{-1}$ factor. The resulting vacuum energy therefore exhibits the
characteristic finite-size scaling of a Casimir energy. Equation \eqref{eq:VacuumEnergyDimensionlessIntegrals} reduces to
Eq.~\eqref{eq:VacuumEnergyCurvedSpacetime} upon introducing the characteristic time scales \eqref{eq:tau1}, \eqref{eq:tau2}.

\subsection{Extension to twisted and open boundary conditions}
The previous derivation can be extended to twisted or open boundary conditions, provided $f$ is a function of $x/L$. Since the curvature-induced contributions to the vacuum energy are independent of the choice of boundary conditions, the only modification consists in fixing the constant $k_0$. Using the same matching procedure as discussed previously, the vacuum energy takes the general form 
\begin{equation}
    E_\text{vac}
    = E_\text{vac}^\text{flat}(\tilde{L})
    - \dfrac{\hbar}{24\pi L}\int_0^1 \dfrac{\dd u}{v_F(u)}\left(\dfrac{\dd v_F(u)}{\dd u}\right)^2.
\end{equation}
where $E_\text{vac}^\text{flat}(\tilde{L})$ denotes the
flat-spacetime vacuum energy for the boundary conditions under consideration, evaluated at the effective length $\tilde{L}$.

Therefore, for twisted boundary conditions, 
\begin{equation}
\begin{aligned}
    E_\text{vac} &= \frac{2 \pi \hbar v_F}{\tilde{L}}\left[\varphi(\varphi-1)+\dfrac{1}{6}\right]\\
    &- \dfrac{\hbar}{24\pi L}\int_0^1 \dfrac{\dd u}{v_F(u)}\left(\dfrac{\dd v_F(u)}{\dd u}\right)^2, 
\end{aligned}
\end{equation}
and for open boundary conditions, 
\begin{equation}
    E_\text{vac} = -\dfrac{\pi \hbar}{24L\int_0^1 \frac{\dd u}{v_F(u)}}- \dfrac{\hbar}{24\pi L}\int_0^1 \dfrac{\dd u}{v_F(u)}\left(\dfrac{\dd v_F(u)}{\dd u}\right)^2.
\end{equation}
We stress that, for open boundary conditions, the above formula is valid provided the velocity profile satisfies $v_F'(0) = v_F'(L)$. Otherwise, additional boundary contributions to $E_{\mathrm{vac}}$ must be taken into account \cite{Herzog2016}.

\section{Inhomogeneous armchair graphene nanoribbons}
\label{app:GrapheneNanoribbons}

In this appendix, we describe the tight-binding
model of inhomogeneous armchair graphene
nanoribbons considered in Sec.~\ref{sec:Graphene} and explain
how the lattice Casimir energy is extracted
numerically.

\begin{figure}
    \hspace{-0.2cm}\includegraphics[scale=1.17]{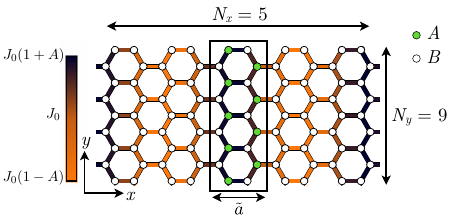}
    \caption{\label{fig:AppGraphene} Inhomogeneous graphene nanoribbon with armchair boundary conditions on the $y$-direction, and periodic boundary conditions on the $x$-direction. The nanoribbon consists of $N_x$ cells of period $\tilde{a}$ in the $x$-direction and $N_y$ atomic layers along the transverse $y$-direction. The elementary cell is highlighted by the black rectangle. The configuration shown corresponds to $N_x = 5$ and $N_y = 9$. The distinction between $A$ and $B$ sublattices is only shown in the elementary cell for the sake of clarity.}
\end{figure}

The lattice geometry is illustrated in Fig. \ref{fig:AppGraphene}. We consider a honeycomb lattice with armchair edges, consisting of $N_x$ cells along the longitudinal ($x$) direction, and $N_y$ atomic layers along the transverse ($y$) direction. We denote by $\tilde{a}$ the longitudinal lattice period, such that the longitudinal length is $L_x = N_x \tilde{a}$. Periodic boundary conditions are imposed along the longitudinal direction, while open boundary conditions are imposed along the transverse direction. 

In order to describe the dynamics of electrons on this lattice in a tight-binding framework, we introduce two sublattices $A$ and $B$, equally distributed with each cell. We introduce the fermionic annihilation operators $\hat{a}_{N,j}$ and $\hat{b}_{N,j}$ associated with the two sublattices. Here, $N = 1,\cdots, N_x$ is a longitudinal cell index, and $j = 1, \cdots, N_y$ labels the position on the transverse direction. The spatial inhomogeneity is introduced through a position-dependent nearest-neighbor hopping amplitude $J_n(N) = J_0 f_n(N\tilde{a})$, where
\begin{equation}
    f_n(x) = 1+A\sin(2\pi n x/L_x),
\end{equation}
with $0\leq A<1$, and $n\in \mathbb{N}$. The Hamiltonian that reproduces the inhomogeneous pattern shown in Fig. \ref{fig:AppGraphene} is 
\begin{widetext}
    \begin{equation}
    \label{eq:GrapheneHamiltonian}
        \begin{aligned}
            \hat{H}=-\sum_{N=1}^{N_x}\Bigg\{&
            \sum_{\substack{j=1\\j\text{ odd}}}^{N_y}
            J_n\left(N+1/2\right)
            \hat{a}_{N,j}^{\dagger}\hat{b}_{N,j} +\sum_{\substack{j=1\\j \text{ even}}}^{N_y}
            J_n(N)
            \hat{a}_{N-1,j}^{\dagger}\hat{b}_{N,j}
            \\
            &+\sum_{\substack{j=1\\j \text{ odd}}}^{N_y-1}
            \left[
            J_n\left(N+1/4\right)
            \hat{a}_{N,j}^{\dagger}\hat{b}_{N,j+1}
            +
            J_n\left(N+3/4\right)
            \hat{a}_{N,j+1}^{\dagger}\hat{b}_{N,j}
            \right]
            \\
            &+\sum_{\substack{j=1\\j \text{ even}}}^{N_y-1}
            \left[
            J_n\left(N+1/4\right)
            \hat{a}_{N,j+1}^{\dagger}\hat{b}_{N,j}
            +
            J_n\left(N+3/4\right)
            \hat{a}_{N,j}^{\dagger}\hat{b}_{N,j+1}
            \right]
            +\text{h.c.}
            \Bigg\}.
        \end{aligned}
    \end{equation}
\end{widetext}
Numerical diagonalization of the corresponding $2 N_x N_y\times 2 N_x N_y$ single-particle Hamiltonian yields the single-particle eigenvalues
$\{\varepsilon_\alpha\}$. In the homogeneous limit, we recover the spectra  shown in Fig. \ref{fig:SecV1}(b).

To compute the lattice Casimir energy, we numerically evaluate the ground-state energy $E_0(N_x)$ for fixed values of $A, n$ and $N_y = 3m+2$, with $m\in \mathbb{N}$. At half-filling, the ground-state energy is
\begin{equation}
    E_0 (N_x) = \sum_{\varepsilon_\alpha \leq 0} \varepsilon_\alpha.
\end{equation}
The resulting data are fitted with the finite-size ansatz
\begin{equation}
    E_\text{fit}(N_x) = e_0 N_x + a_0+\frac{a_1}{N_x}+ \frac{a_2}{N_x^2}
\end{equation}
in the large system-size limit. The lattice Casimir energy is extracted by subtracting the extensive and size-independent contributions 
\begin{equation}
    E_\text{Cas}(N_x) = E_0(N_x) - e_0 N_x - a_0.
\end{equation}

\section{Local energy density}
\label{app:EnergyDensity}

Usually, the Casimir effect is studied in homogeneous systems. In such systems, the vacuum energy is distributed uniformly across space, so studying the local energy density provides no additional information. In contrast, in an inhomogeneous system, translational invariance is explicitly broken, and the vacuum energy density acquires a nontrivial spatial structure. The local energy density therefore contains information that cannot be recovered from the integrated energy alone, making it an interesting quantity to study. In this work, however, only the finite size corrections to the local energy density are studied, as they are the ones that give rise to the Casimir energy. We now discuss how such contributions can be extracted. This quantity is also of experimental interest, as recent advances in ultracold-atom quantum simulators and quantum gas microscopy make local observables in optical lattices increasingly accessible, enabling the reconstruction of energy-related quantities at the microscopic level~\cite{GrossBakr2021}.

We consider finite inhomogeneous lattice systems described by a Hamiltonian of the form
\begin{equation}
\label{eq:GenericInhomogeneousHamiltonian}
    \hat{H} = \sum_{j=1}^N f(x_{j+\alpha})\,\hat{h}_j ,
\end{equation}
where $\hat{h}_j$ is identical for all lattice sites, and $\alpha\in \ [0, 1)$. Here, $\hat{h}_j$ may be a non-interacting (Section \ref{sec:InhomogeneousCasimir}) or an interacting (Section \ref{sec:J1J2}) Hamiltonian density. Spatial inhomogeneity is introduced through the site-dependent function $f(x_j)$.

In the case where $\alpha = 0$ and $\hat{h}_j = - J_0\hat{c}_j^\dagger \hat{c}_{j+1}+\text{h.c.}$ the Hamiltonian \eqref{eq:GenericInhomogeneousHamiltonian} describes the inhomogeneous tight-binding model \eqref{eq:InhomogeneousTB}.
The local energy density for this system is defined as 
\begin{equation}
    \varepsilon(x_j) = \frac1{a} f(x_{j+\alpha})\bra{\Omega} \hat{h}_j\ket{\Omega},
\end{equation}
where $\ket{\Omega}$ is the many-body ground state of the Hamiltonian \eqref{eq:GenericInhomogeneousHamiltonian}. This quantity contains a bulk contribution as well as finite-size corrections. In this work, we are interested in the finite-size contribution to this local energy density, which contains the lattice Casimir energy density. To properly extract this contribution to the local energy density, it is essential to subtract the bulk contribution. In general, the explicit form of the bulk energy density is not known. For the class of models considered here \eqref{eq:GenericInhomogeneousHamiltonian}, however, its structure can be inferred:
\begin{equation}
\label{eq:BulkEnergyInhomogeneous}
    \varepsilon_\text{b}(x_j) = f(x_{j+\alpha})\varepsilon_\text{b,h},
\end{equation}
where b stands for bulk, and h stands for homogeneous. Therefore, $\varepsilon_\text{b,h}$ denotes the energy density of the corresponding homogeneous lattice model. For example, for the inhomogeneous tight-binding model $\varepsilon_\text{b,h} = -2J_0/a \pi$. The form of the bulk energy-density \eqref{eq:BulkEnergyInhomogeneous} follows from the fact that the Hamiltonians considered in this work are all of the form \eqref{eq:GenericInhomogeneousHamiltonian}, where the inhomogeneity enters multiplicatively. 

\begin{figure}[h]
    \hspace{-0.2cm}\includegraphics[scale=1.19]{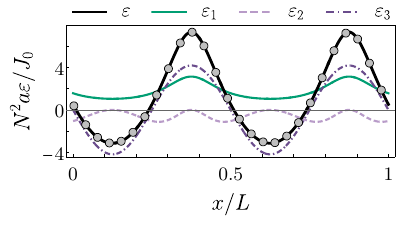}
    \caption{\label{fig:FigSec4_3} Ground-state energy density as a function of position for $n = 2$, $N=400$ and $A = 1/2$. Circles denote the lattice energy density, the solid black curve represents the curved-spacetime quantum field theory prediction $\varepsilon$, the green solid curve corresponds to $\varepsilon_1$, the dashed curve is $\varepsilon_2$ and the dot-dashed curve represents $\varepsilon_3$.}
\end{figure}

Knowing the form of the bulk energy density, the lattice Casimir energy density is computed using
\begin{equation}
    \varepsilon_\text{Cas}(x_j) =  \varepsilon(x_j)-\varepsilon_\text{b}(x_j).
\end{equation}
The form of the lattice Casimir energy density is shown in Fig.~\ref{fig:FigSec4_3}. 

This quantity can be directly compared to the Casimir energy density computed from the low-energy theory. We showed in Appendix \ref{App:AnomalousWardIdentities} that the local energy density for the metric \eqref{eq:ITBMMetric} has three contributions $\varepsilon(x) = \varepsilon_1(x) +\varepsilon_{2}(x)+\varepsilon_{3}(x)$, where
\begin{subequations}
\label{eq:VacuumEnergyDensity} 
    \begin{align}
        \varepsilon_1(x) &= \dfrac{\pi\hbar}{3v_{F}(x)}\left(\int_0^L \dfrac{\dd x}{v_F(x)}\right)^{-2}, \label{eq:Energy1} \\
        \varepsilon_{2}(x) &= - \dfrac{\hbar}{24\pi v_F(x)}\left(\dfrac{\dd v_{F}(x)}{\dd x}\right)^2,\label{eq:Energy21} \\
        \varepsilon_{3}(x) &=  \dfrac{\hbar}{12\pi}\dfrac{\dd^2 v_{F}(x)}{\dd x^2}. \label{eq:Energy22}
    \end{align}
\end{subequations} 

The three contributions \eqref{eq:VacuumEnergyDensity} are shown in Fig.~\ref{fig:FigSec4_3}, and compared with the lattice Casimir energy. Once again, the curved-spacetime quantum field theory prediction shows excellent agreement with the lattice energy density.

\end{document}